\documentclass[11pt,a4paper]{article}

\usepackage[utf8]{inputenc}
\usepackage[T1]{fontenc}
\usepackage{mathptmx}
\usepackage{amsmath,amssymb}
\usepackage{graphicx}
\usepackage{bm}
\usepackage{dcolumn}
\usepackage{booktabs}
\usepackage[numbers,sort&compress]{natbib}
\usepackage[margin=2.5cm]{geometry}
\usepackage[colorlinks=true,allcolors=blue]{hyperref}
\usepackage{etoolbox}

\newcommand{\NEnsemble}{\cal{N}}
\newcommand{\EEnsemble}{\cal{E}}

\newcommand{\eeq}{\end{equation}}
\newcommand{\beq}{\begin{equation}}
\newcommand{\nuq}[1]{\label{#1} \eeq}
\newcommand{\ba}{\begin{array}}
\newcommand{\ea}{\end{array}}

\title{Dynamical Indicators of Node Importance for Network Avalanches and Their Relation to Centrality Measures}

\author{Giorgio Mantica$^{1,2,3}$\thanks{Corresponding author: \href{mailto:giorgio.mantica@uninsubria.it}{giorgio.mantica@uninsubria.it}}
\and Samra Sana$^{1,2}$
\and Luca Alberti Archetti$^{1,2}$\\[1ex]
$^1$\,Center for Nonlinear and Complex Systems, Dipartimento di Scienza ed Alta Tecnologia,\\
Universit\`a degli Studi dell' Insubria, Como, Italy\\
$^2$\,INFN sezione di Milano, Gruppo collegato di Como, Italy \\
$^3$\,Indam, Gruppo Nazionale di Fisica Matematica, Italy}
\date{\today}

\begin{document}
\maketitle

\begin{abstract}
Centrality measures have been widely employed to interpret and predict the role of different nodes in dynamical processes on networks. These measures are based on the adjacency matrix of a network, often in a refined setting, where it also encodes the intensity of different links between nodes. These purely topological properties are static: in this paper we adopt a dynamical approach, by focusing on the phenomenon of excitation cascades, or avalanches, which enables us to introduce dynamical indicators of the importance of different nodes in initiating this process. We study these quantities in a model dynamical system mated with two prototypical networks. Since these dynamical indicators cannot be known beforehand, that is, before the dynamics takes place, we study their correlation with static centrality measures, which to the contrary can be computed in advance and can act as proxies of the former. We observe a surprisingly varied landscape of the correlation map, depending on network class and on dynamical regime.
\end{abstract}

\begin{quotation}
Avalanches in networks are a phenomenon of paramount importance, if nothing else, for the dynamics of the brain, the spread of infections, the reliability of the electrical power grid. It is evident that in these processes different nodes of a network assume different relevance. Predating or at least independently of the study of dynamical processes on networks, classical centrality measures were introduced to quantify the importance of nodes. These quantities are based on the topology of a network, encoded in its adjacency matrix and are therefore static;  nonetheless, they have been fruitfully applied also in this second context, where, in addition to structural properties, dynamics plays a fundamental role. We focus attention in this paper on a fully deterministic, many dimensional dynamical system constructed on two networks representative of different classes, by which we can model the phenomenon of avalanches. We introduce a set of dynamical indicators of the importance of nodes in initiating and propagating an avalanche, and study their relations with common centrality measures. The rich variety of results encountered in different dynamical situations (that cannot be captured by static measures) underscores the practical relevance of this investigation.

\end{quotation}

\section{Introduction}

Natural or artificial processes that involve a large number of individual elements rely on a delicate balance of their behaviors to function properly. Think for example of animal species interacting via a food chain. Whether they themselves are elements of this chain or they compete with others  for food, if one of these species either fades due to a spreading disease, or its number increases abnormally (we shall refer to these instances by saying that the species' dynamics enters an {\em anomalous regime}, as opposed to that of {\em regular} or {\em baseline} motion) it can alter the dynamical equilibrium of other species and this can at times trigger a {\em cascade} of excitations in the natural habitat, see \cite{mon06,all09} and references therein.
The same process can also happen (this is just a second example of many possible) in a network of power suppliers and high voltage distribution, where collective failures stemming from a single one have been reported \cite{kin05,alb04}.

When a disturbance like those just quoted happens in a network, observation must promptly be turned into intervention, to quench immediately its propagation: think {\em e.g.} of the exponential propagation of infections \cite{and12}---and of papers studying this phenomenon! Quite naturally then, a major problem in the theory of network dynamics is to compute the vulnerability of different nodes, so to identify where the first action must be aimed. This problem is related to defining the {\em importance} of different nodes, seeking quantities that could serve as a predictor of such vulnerability.

At the coarsest level, importance can be related to the topological properties of the network, mathematically defined in terms of various indicators, which collectively take the name of {\em centralities} (that can also be termed {\em classical}, or {\em static}). A large family of such quantities have been defined in the literature \cite{bea65,fre77,fre79,bon87,bra01,be15,lu16}. Yet, in a {\em dynamical} network, topology is not the only essential ingredient, dynamics being equally important: in fact, such networks consists of a set of {local} dynamical systems linked {according to} well defined {topology} and {interaction rules} \cite{pol93,wat98,bla06,pik02,boc06,afr07,new03,new08,new10,koi10}. As a consequence, importance of nodes should be defined under this more general perspective.

In this paper we study the relation between the most common topological characterization of nodes importance and suitably defined {\em dynamical indicators}, which focus on the phenomenon of excitation cascades, or avalanches. We study these quantities on an abstract model of dynamical network \cite{manxx}, which has the advantage of permitting analytical estimates, numerical computation of large statistical ensembles of dynamical realizations, and at the same time is sufficiently versatile to mimic real world situations.

The novelty of our approach is two-fold.
Relations among different centrality measures and their effectiveness (say, to indicate which nodes should be first isolated to prevent spreading of an infection, or be protected against an external attack of any sort) have been thoroughly studied, see {\em e.g.} \cite{cal00,coh00,alb00,jeo01,hol02,cru03,coh03,cru04,sch11,iye13,sha15,ca22}.
We aim to enlarge this study by adding a {\em dynamical} perspective, introducing a set of dynamical centralities, that we shall study in the model system just mentioned.

Secondly, avalanches in networks have also been widely studied, mostly in a stochastic approach, where excitations are transmitted with a certain probability. The picture that emerges (in extreme synthesis) is the following: when this probability is small, excitations typically fade within a small neighborhood of the initially excited node. To the contrary, when its value exceeds a {\em critical} threshold, a sort of second order phase transition occurs, and excitations can attain the whole network \cite{sta94,eur02,lar11,lar12,fri12,kar14,bot17,ham14,cir25}. This behavior, typically established in stochastic systems, has been confirmed in fully deterministic models \cite{rul02,cab20}, including the one that we will investigate here \cite{manxx}. It is plausible to expect that the dynamical importance of nodes be different in the two regimes just described: we therefore aim to study the relation among static centralities and dynamical indicators in both situations. Particular attention will be devoted to the critical regime that is particularly relevant in the dynamics of the brain \cite{arc06,beg07,lev07,mag09,she09,arc10,lar11,fri12,lar12,she13,lu16b,ber17,bot17,ka17,kan19,cab20}.

The scheme of this paper is the following. In the next section we briefly review the common centrality measures that we will study and we introduce the basic notations. Next, in Section \ref{sec-networks} we describe the topology of two prototypical graphs on which we will construct a dynamical network. These graphs fall in two very different categories \cite{erd59,bar99,alb02,boc06,coh10,new10} namely those of random graphs with low cardinality links per node, for Network A, and of Albert Barabasi power-law link distribution, for Network B.

The low dimensional dynamical system sitting on each node of the two graphs previously introduced is described in Section \ref{sec-dynamical}. These {\em local} systems are coupled according to a {\em deterministic} rule introduced in reference \cite{manxx} where the reader can find its complete description. For the aims of this paper it suffices to say that it depends on a variable parameter, $\kappa$, varying which different dynamical regimes originate: subcritical, critical and supercritical.  We also describe in this section the phenomenon of {\em avalanches} that we illustrate with the aid of a {\em raster plot}. In Section \ref{sec-dynind}, we introduce mathematical quantities---we call them {\em dynamical indicators}---to gauge their intensity and duration.
All nodes in the network are artificially excited a large number of times, so to provide a statistical sample of avalanches: average value and tail probability of each dynamical indicator are computed and passed to further analysis, but before that they are plotted in Section \ref{sec-distrib}, together with the values of centrality measures for each node.


Successive analysis consists of computing the statistical correlation among different quantities, static and dynamic: in Section \ref{sec-correcen} relations among centrality measures are studied, a well investigated topic, see {\em e.g.} \cite{ben13,be15,old19}. Our aim here is limited to the six chosen centrality measures for the two networks under investigation, prodromic to the investigation of their relation with dynamical indicators. Then, in Section \ref{sec-corredin} we focus on correlations between dynamical indicators, for the two networks and in dynamical regimes around and above criticality.

In Section \ref{sec-corremix} we finally turn to  correlations between centrality measures and dynamical indicators and in Section \ref{sec-pred} we achieve our goal: we single out which measure in the first group is the best proxy for each indicator in the second group, in different dynamical situations. We find that this association has a much richer structure than could have been expected beforehand, as we discuss in the Conclusions.

\section{Centrality measures}
\label{sec-central}

We now recall the basic definitions of graph theory, mainly to fix notation, since we will use two slightly different conventions than the usual.
A graph is a pair G = $(\NEnsemble,\EEnsemble)$ where $\NEnsemble$ $ = \{1,2,\ldots,N\}$
is a non empty set whose elements are called nodes and can be identified with the first $N$ natural numbers and $\EEnsemble$ $ = \{(i,j)_1,(i,j)_2,\ldots,(i,j)_L\}$ is a set of ordered pairs of elements of $\NEnsemble$, called edges, that represent a direct link from node $i$ to node $j$. These two sets are mathematically encoded in the adjacency matrix $A$:
\[
A_{ij} = \left\{
\begin{array}{cl}
1 & \mbox{there is an edge going from node i to node j} \\
0 & \mbox{otherwise}
\end{array}
\right.
\]
We do not assume $A$ to be symmetric. It can be augmented into a transition matrix, when a weight is assigned to each link.

Centrality measures are constructed on the basis of the adjacency matrix $A$.
A first such measure is the number of outgoing links from a node:
$W_i = \sum_j A_{ij} $. The vector $\mathbf W$ is therefore obtained by the action of the matrix $A$ on a vector of ones $\mathbf{u}$: $u_j=1$ for all $j$:
\beq
\mathbf{W} = A \mathbf{u}
\nuq{eq-wcen}

A \textit{path} from node $l$ to node $j$ is an ordered sequence of nodes $\{l,l_1,l_2,\ldots,l_k,j\}$ starting from $l$ and ending in $j$, with the property that transitions in the sequence happen on edges: $A_{l,l_1}=A_{l_1,l_2}=\ldots,A_{l_{k-1},l_k}=A_{l_k,j}=1$. The length of a path is the number of visited edges: in the above example, it is $k+1$. A geodesics between two nodes is a path of minimal length connecting the two. Clearly, more than one geodesic may exist between two nodes (or none, if the graph is disconnected). Define
$\sigma_{lj}$ as the number of geodesics from node $l$ to node $j$. Furthermore, let $\sigma_{lj}(i)$ be the number of geodesics that connect node $l$ to node $j$ and pass through node $i$.
Betweeness centrality of node $i$, $B_i$ is then defined via
\beq
B_i = \sum_{l,j \ne i}\frac{\sigma_{lj}(i)}{\sigma_{lj}},
\nuq{eq-bet1}
that is, the fraction of the number of geodesics from $l$ to $j$ that also pass through the node $i$ \cite{fre77,fre79} and will therefore be null when $\sigma_{lj}$ is so.
 We compute it using Brandes algorithm \cite{bra01}.

Thirdly, we will define the eigenvalue centrality $E_i$ of node $i$ is as the $i$-th component of the left eigenvector of $A$ corresponding to the largest real eigenvalue $\lambda_M$ (as opposed to the right eigenvector \cite{bon72,bon87}). $\lambda_M$ is also the spectral radius of $A$, $\rho(A)$, as it follows from the Perron Frobenius theorem.

Next, we follow Restrepo {\em et al.} \cite{res06} and consider $\hat{A}^i$, the matrix $A$ when the $i$-th line and column are set to zero. This means effacing all links exiting and entering the node $i$, thereby practically cutting the site $i$ away from the network.
We then define as a perturbation centrality (called {\em dynamical importance}) the difference
\beq
D_i = \rho(A) - \rho(\hat{A}^i).
\nuq{cen-ott1}
This quantity, which is clearly positive or null, measures the reduction in spectral radius obtained by effacing the node $i$. Bounds for the spectral radius after node removal are discussed in \cite{li12}. A perturbative calculation of this quantity has been originally developed by Rudy Marcus in the context of chemical reactions \cite{mar01}. See \cite{nos22} for a numerical investigation of this theory.

Further: Leo Katz has introduced a centrality measure  \cite{kat53} that generalizes the quantity $W_i$. In fact, recall the equation $\mathbf{W} = A \mathbf{u}$ and consider its generalization into $\mathbf{W}^n = A^n \mathbf{u}$. It is a standard result that the $i$-th component of $\mathbf{W}^n$ is the number of different paths out of the node $i$ of length $n$. Since this number typically increases geometrically, it is conveniently rescaled by a geometrically decreasing sequence $\alpha^n$, and finally summed over $n$, to obtain the vector $\mathbf K$ of Katz centralities:
\beq
\mathbf{K} = \sum_{n=01}^\infty \alpha^n A^n \mathbf{u} = \frac{\alpha A}{I - \alpha A} \mathbf{u} .
\nuq{eq-katzc}
For the series not to diverge, and the operator in the last equivalence to be bounded, the spectral radius of $\alpha A$ must be smaller than one: to achieve this fact in this paper we choose $\alpha = 1/(2 \rho(A))$, so to be in between two limits, for $\alpha$ tending to zero on one side, and to $1/\rho(A)$ on the other, which yield the $W_i$ and the $E'_i$ centralities, respectively \cite{be15}, the latter being the components of the {\em right} eigenvector of $A$. It will not be considered in this work.
Quite in the same way, one can define a vector $\mathbf{K}'$ be replacing $A$ by its transpose in eq. \ref{eq-katzc}. This different centrality focuses on the number of different paths {\em ending} in a node.
A note about conventions: $\mathbf{K}$ in eq. \ref{eq-katzc} is consistent with Bonacich's replication \cite{bon87} of the original Katz' index  \cite{kat53}, which to the contrary coincides with $\mathbf{K}'$.

The reason behind our choice of centralities and conventions is the following. We will consider six centrality measures for each node: $W_i,B_i,E_i,D_i,K_i$ and ${K}'_i$, for $i=1,\ldots,N$. Two of them rely principally on edges {\em exiting} from a node: $\mathbf{W}$ and $\mathbf{K}$, this latter tending to the components of the right maximal eigenvector when $\alpha \rho(A)$ tends to one. Two more are based on {\em entering} links in a node: $\mathbf{E}$ and $\mathbf{K'}$, the latter being the number of such entering links for $\alpha=0$. Finally, $\mathbf{D}$ and $\mathbf{B}$ have no explicit connection to incoming/outgoing link properties. Indeed, these quantities have been previously related to dynamical behaviors: for example, the right eigenvector components of $A$ were linked the probability that a cascade originating at a node lasts a certain amount of time \cite{lar12}, while the left eigenvector components has been shown to quantify the spreading efficiency of such node \cite{klem12}.

To conclude this section, notice that the above quantities can be generalized to weighted directed networks, where the entries of $A$ are positive or null and represent the multiplicative factor in the transmission of quantities (material, information, signal) along the network.

\section{Two Prototypical Networks}
\label{sec-networks}

\begin{figure}
\centerline{\includegraphics[height=9cm,angle=270]{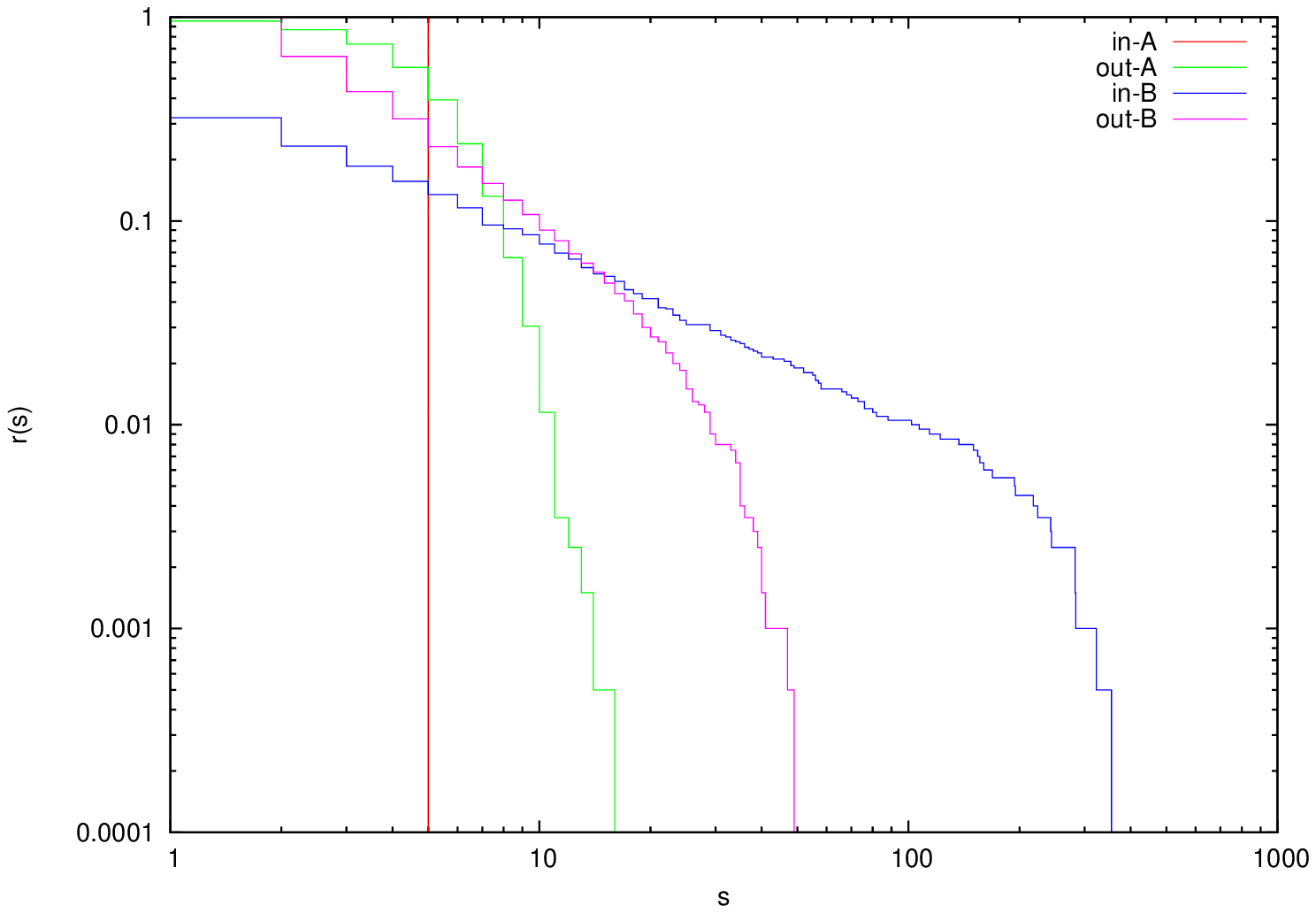}}
\caption{Measure of the tail of the distribution of incoming and outgoing links of a node, for networks A and B. Entering links in each node of Network A are in the number of five.}
\label{fig-links}
\end{figure}

In this work we consider two radically different prototypical networks. Network A is constructed as a random graph \cite{ne01} according to the following simple prescription: each node has the same number $m$ of incoming links, starting from $m$ different nodes chosen at random. It is not difficult to show that in this case the number of outgoing links from a node follows a binomial distribution, well approximated by a Poissonian when $m \ll N$. In our implementation of Network A we have chosen $m=5$, $N=2000$. 
Network B is a directed scale-free network constructed according to the full Barabasi-Albert two-steps scheme: i) growth via preferential attachment by in-degree, ii) creation of internal edges between existing nodes \cite{bar99}.
In Figure \ref{fig-links} we plot $r(s)$, the fraction of nodes with {\em more than or equal to} $s$ exiting (respectively, incoming) links, for the two networks.

Results presented in this paper are for a single realization of each network. We have verified that they are consistent among different realizations when the number of nodes is sufficiently large ($N=2000$ in our case) and the construction parameters are kept constant, so that it is the general structure of the network that makes a difference. Independence of the main network properties on the specific realization within a class has been found elsewhere, see {\em e.g.} \cite{iye13}

\section{Network Dynamics and Excitation Cascades: Avalanches}
\label{sec-dynamical}

We now consider a set of low-dimensional dynamical systems, coupled among each other in a network structure. The particular model we consider here has been introduced in \cite{manxx}. On each node $i$ of a directed graph $G=({\cal N,E})$ ``sits'' a dynamical system, with phase space $X_i$ and dynamical variable $x_i$.
$X_i$ is parted in two disjoint subset, $X_i = Y_i \cup Z_i$ of {\em baseline} (or {\em regular}) and {\em anomalous} motion, respectively. Both $Y_i$ and $Z_i$ are modeled by the unit interval $[0,1]$. The full phase space is $\mathbf{X} = \prod_i X_i$ and the time evolution (we assume time to be discrete) is effected by a composition of two maps.

The first map acts internally in each $X_i$. At each time step, if $x_i$ belongs to $Y_i$, it is mapped into the same set by the asymmetric tent map $f$: $x \rightarrow f(x)$ where
\begin{equation}
f(x)
=\left\{
\begin{array}{l}
 10/7\; x, \mbox{ for }  x \leq 7/10,   \\
 10 (1-x)/ 3 \mbox{ for } 7/10 \leq x \leq 1. \\
\end{array}
\right.
\end{equation}
On the other hand, when $x_i$ is in $Z_i$, it is mapped to $Z_i$ by the same map $f$ {\em except} when it belongs to a small {\em recovery} subset $R_i \subset Z_i$, in which case it is mapped {\em from} $Z_i$ {\em to} $Y_i$. This simulates a spontaneous recover from excitation.
It is to be remarked that, being these dynamics chaotic, they are extremely sensitive to small differences in the system's variables and, as such, practically unpredictable: as a consequence, the recovery times just described have been shown to follow a Poisson law statistic, whose parameters can be determined by ergodic theory \cite{manxx}.

Since the map just described acts independently in each individual system $X_i$, we call it the {\em local dynamics}. The second map, which acts immediately after the former, models the interaction between subsystems and the transmission of excitations. It leaves unmodified the variables $x_i$ in the anomalous region, but it may alter those in the regular region.
Suppose that $x_i \in Y_i$ and that a system $X_j$ {\em upstream} it ({\em i.e.} $j$ such that $A_{ji}=1$) is evolving in the anomalous regime: $x_j \in Z_j$.
Then, this latter may (or may not) transmit the excitation to $X_i$, mapping $x_i$ into the region of anomalous motion. This can be determined in different ways. It can be a probabilistic event, as in most approaches (see {\em e.g} \cite{eur02,lar11,lar12,sha15}); here we follow the {\em deterministic} scheme in \cite{manxx}, whose exact details are not important (the reader can find them in Sect. III B of the cited work), except that it depends on a parameter $\kappa$: the larger the product $\kappa x_j$ the more important the influence of $X_j$ on $X_i$ that can effect the excitation of this latter.
To sum up: composition of the coupling transformation just described with the local map yield the full dynamical system $\Phi : \mathbf{X} \rightarrow \mathbf{X}$ that we are about to study.

\begin{figure}
\centerline{\includegraphics[height=9cm,angle=270]{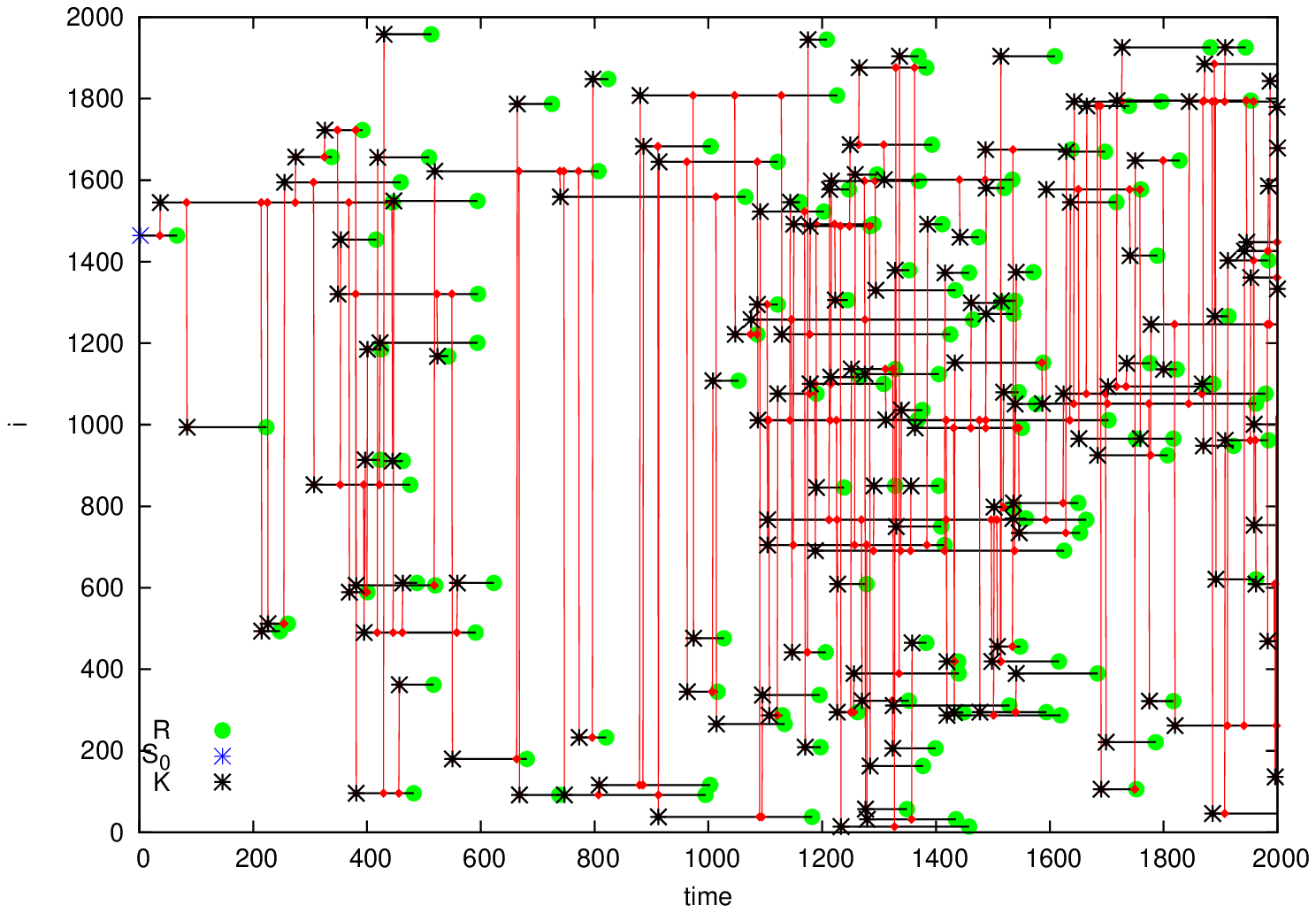}}
\caption{Raster plot of the dynamics of Network A for $\kappa=5 \; 10^{-3}$. The horizontal axis is discrete time $t$, and the vertical axis is $i$, the $X_i$ system label. $S_0$ is the initial excitation of one node, $K$ is a transmitted excitation and $R$ is a recovery event, when a node returns to regular operation. See text for explanation of the symbols.}
\label{fig-rast1}
\end{figure}

Thanks to the action of the map $\Phi$, localized excitation of a single node can involve more and more nodes and eventually spread to the full network.
This sequence of events is clearly revealed by a generalization of the {\em raster plot} usually employed in neurophysiology \cite{beg03,cab20}: Figure \ref{fig-rast1}.
In the picture, a blue asterisk at position $(t,i)$ marks the instant when a system $X_i$ enters the anomalous regime, all other systems being in their regular domain. This excitation is assumed to be instantaneous, caused by an event {\em outside} the network, like {\em e.g.} a viral infection of the individual $i$ from somebody not among its usual connections, or a sudden variation of the environment of the species $i$ or, as a further example, a lightning hitting the power plant $i$. The system $i$ (we shall from now on use this shorthand notation for $X_i$) evolves in the anomalous regime for a certain time, marked by a horizontal black segment, until it recovers the regular motion at time $t'$. As explained above, this happens when $x_i$ falls in $R_i \subset Z_i$. Graphically, this event is represented by the green dot at $(t',i)$, terminating the black segment. During this time span system $i$ can excite other systems: this occurrence is marked by vertical red lines, stemming from the black line at $(t'',i)$, where $t<t''<t'$ is the time when excitation occurs, and ending in a black asterisk at $(t'',j)$, being $j$ the excited system. A black horizontal segment at ordinate $j$ then marks the anomalous period of the system $j$ and the process can clearly repeat itself multiple times, yielding what we call a {\em cascade} of excitations, or an {\em avalanche}, \cite{beg03,ber17,cab20}  observed in Figure \ref{fig-rast1}.

\begin{figure}
\centerline{\includegraphics[height=9cm,angle=270]{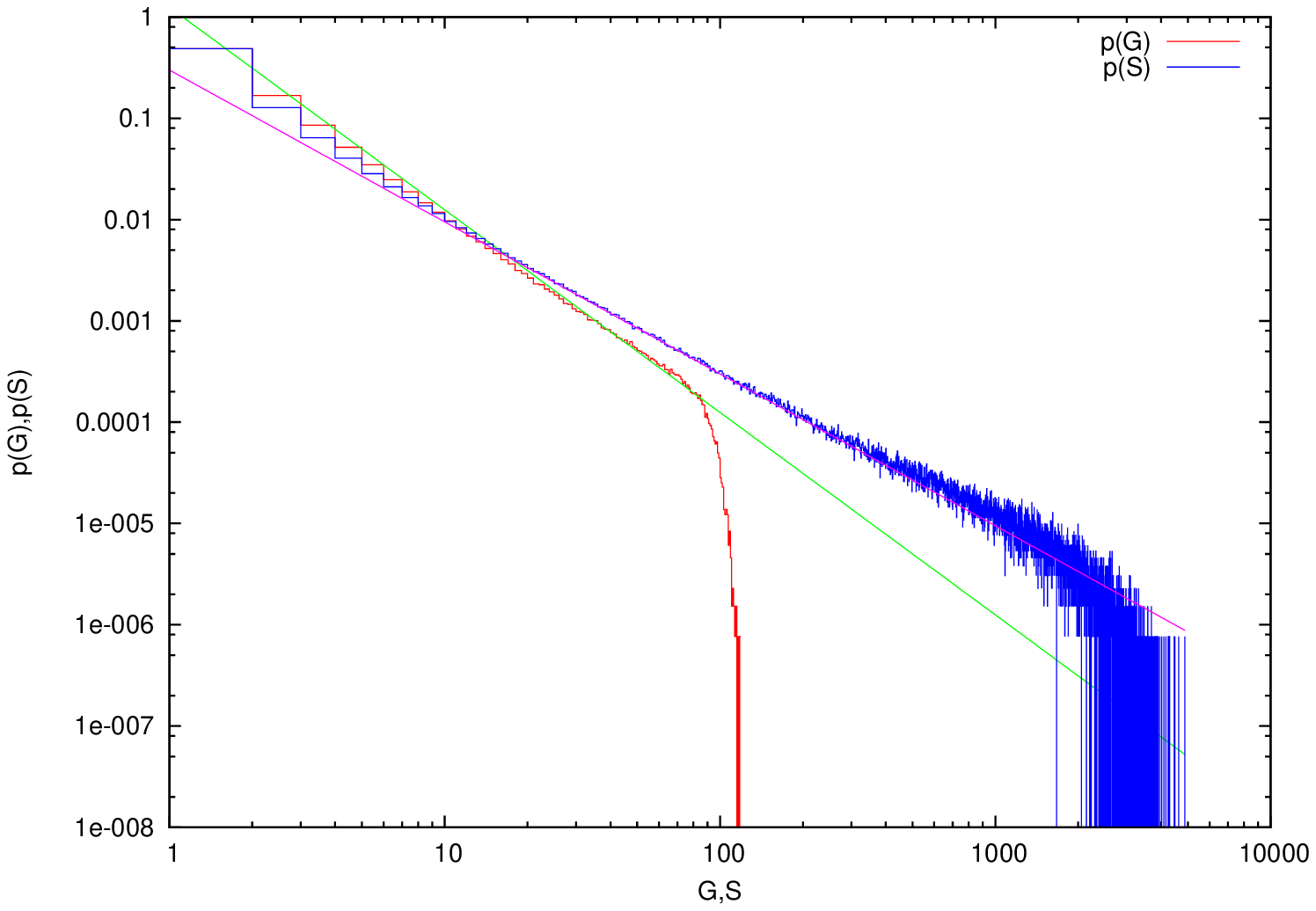}}
\caption{Statistical distribution of $p(G)$ and $p(S)$ for Network A, with $\kappa=4.5 \; 10^{-3}$. Straight lines have slope -2 (green) and -3/2 (red), in accordance with critical scaling theory.}
\label{fig-pgs}
\end{figure}

\section{Dynamical Indicators of Cascade Intensity}
\label{sec-dynind}

Let us now focus on the initial excitation (the blue asterisk in Figure \ref{fig-rast1}). As mentioned, this stems from an external event. Clearly, not all initial excitations lead to a large avalanche, nor all induced excitations (black asterisks) in their turn filiate long trees. The system being chaotic, small differences in the dynamical variables of the local systems can lead to vastly different results. Yet, statistical analysis comes to help: we compute averages over cascades, alternatively starting from all sites of the network. This analysis will help to reveal the different capacity of nodes of initiating large avalanches and this constitutes a means to introduce a series of dynamical centrality measures that we term dynamical indicators. We thereby define:
\begin{itemize}
\item $G$, the generation number. Since excitation events are causal and one-to-one, a cascade is structured as a tree. Then, $G$ is the number of levels of the tree---also, the length of the longest walk in the tree, counting the number of visited nodes from the root to one of the leaves.
\item $S$, the total number of excitation events.
\item $T$, the time span of the cascade: the length of the time interval between the first and the last excitation.
\item $H$, the largest number of nodes found in the anomalous regime at the same time.
\end{itemize}

We perform the following statistical analysis: after exciting a node, we compute the above quantities for the ensuing cascade that, notice, could be limited to that very node, in which case we clearly have $G=S=H=1$, and $T$ is equal to the recovery time. We do this a large number of times, for each node in the network. If we combine values for all nodes, we obtain the statistical distributions $p(G)$ and $p(S)$ pictured in Figure \ref{fig-pgs}, in the case of Network A, at the critical value $\kappa=4.5 \; 10^{-3}$. The power-laws typical of critical behavior are clearly observed, with the exponents predicted by the theory \cite{har89,sta94,lar12,kar14}:
\beq
  p(G) = \frac{ \# \{ \mbox {cascades with } G \mbox{ generations} \}}{ \# \{ \mbox {cascades}  \} }
  \sim G^{-2}; \;\; p(S) \sim S^{-3/2}
  \nuq{eq-scal}
Theory also predicts that above the critical threshold the probability that a cascade does {\em not} terminate becomes positive. Numerically, we choose to artificially terminate a cascade when its time span $T$ exceeds a very large duration, $T > 20,000$: we classify such cascades as {\em infinite} and we count their relative cardinality with respect to the total number of computed cascades. This number, $0 \leq O \leq 1$ is a further dynamical indicator. The complete analysis of the dynamical Network A, below, at, and above criticality can be found in \cite{manxx}.

Returning consideration to the set of cascades originating from the excitation of a single node, $i$, we compute the average values of the quantities $G,S,T$, and $H$ that we denote by $G_i,S_i,T_i$, and $H_i$, where the statistical sample only includes finite cascades. This yields four dynamical indicators.
Furthermore, we fix a threshold $\theta$ for each of the quantities $G,S,T$, and $H$ (for definiteness, in this paper we use the values $\theta_G = 20, \theta_S = 200, \theta_T = 1600,$ and $\theta_H = 30$, when not differently stated) and compute the fraction of cascades where $G,S,T$ and $H$ separately exceed these thresholds, now including in the count infinite cascades---that obviously exceed all thresholds. This yields four more dynamical indicators for each node $i$, which we denote by ${G_i}'$, ${S_i}',{T_i}'$, and ${H_i}'$. Finally, we record the fraction $O_i$ of infinite avalanches stemming from $i$. In total, we have at our disposal nine different dynamical indicators of the capability of a node to generate a large cascade of excitations.

\begin{figure}
\centerline{\includegraphics[height=9cm,angle=270]{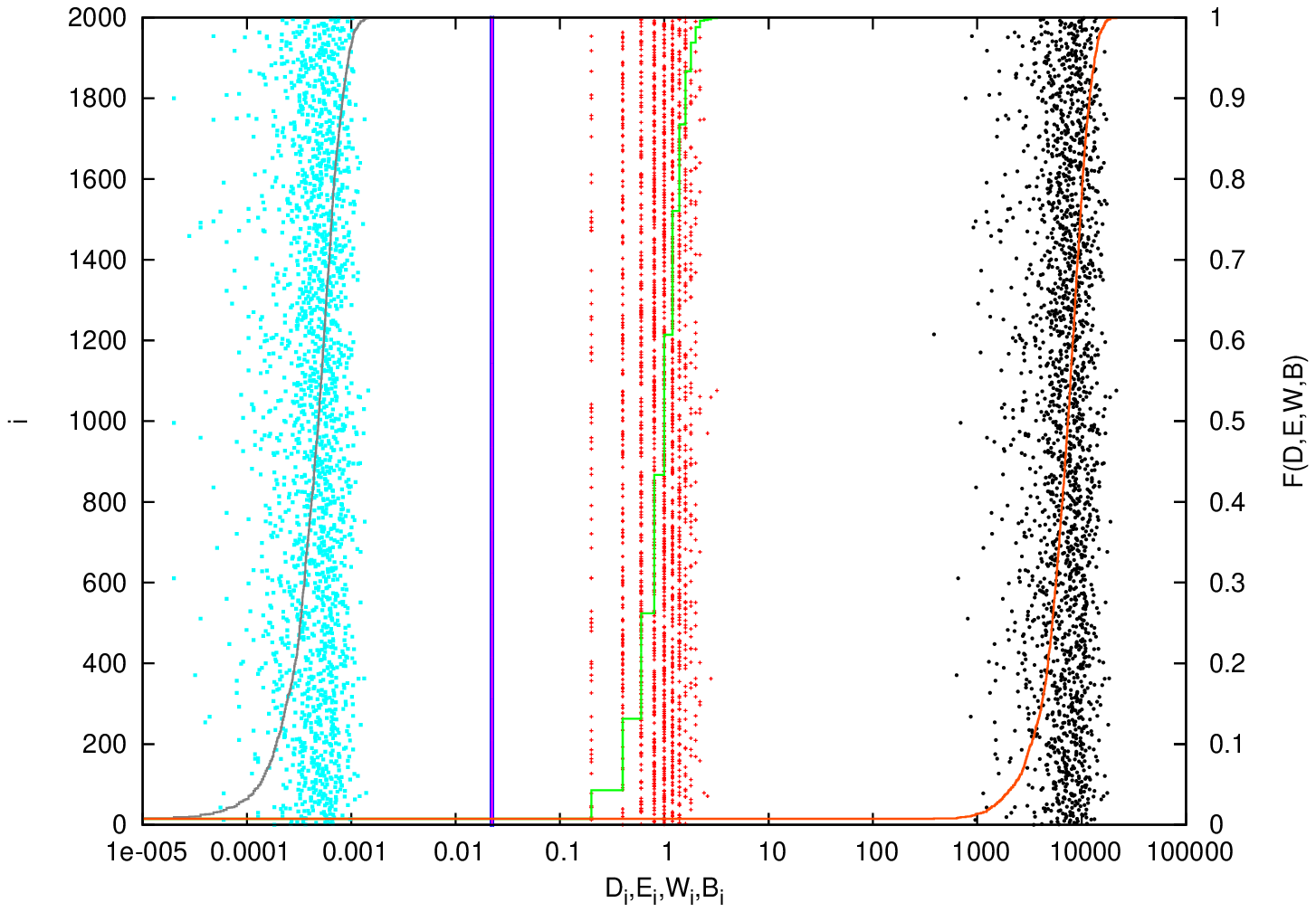}}
\caption{Statistical distribution of $D_i,E_i,W_i,B_i$ for Network A, multiplied by a constant factor. Individual values are reported as light blue dots at $(D_i,i)$ where $i$ is the node index (left vertical scale), similarly for $E_i,W_i,B_i$ (blue, red, black dots). Continuous lines (right vertical scale) colored in grey, magenta, green, and orange, respectively, are the distribution functions of the collection of the individual values of $D,E,W,B$. Notice that all $E_i$ values coincide. For clarity, similar graphs for $K$ and $K'$ are not reported.
}
\label{fig-dis1b}

\end{figure}
\begin{figure}
\centerline{\includegraphics[height=9cm,angle=270]{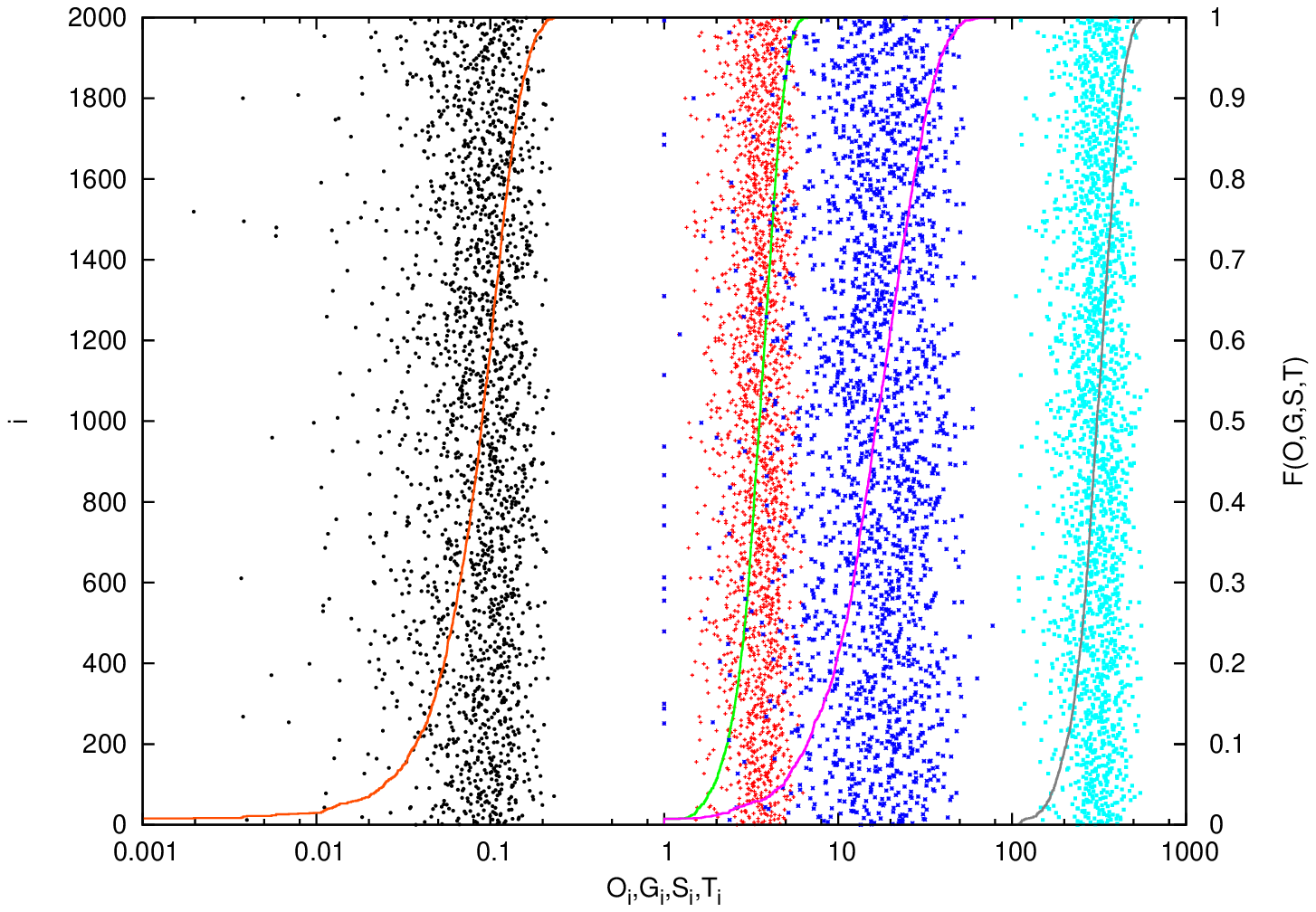}}
\caption{Statistical distribution of $O_i,G_i,S_i,T_i$ for Network A, with $\kappa=5 \; 10^{-3}$. Individual values are reported as black dots at $(O_i,i)$ where $i$ is the node index (left vertical scale), similarly for $G_i,S_i,T_i$ (red, blue, light blue dots). Continuous lines (right vertical scale) colored in orange, green,  magenta, and grey, respectively, are the distribution functions of the collection of individual values of $O,G,S,T$.
}
\label{fig-dis1}
\end{figure}

\section{Distribution functions of centrality measures and dynamical indicators}
\label{sec-distrib}

We can now examine the statistical distribution, in the set of all nodes of the network, of the centrality measures and the dynamical indicators introduced in the previous sections. We start from Network A. Figure \ref{fig-dis1b} plots the individual values $D_i,E_i,W_i,B_i$ for $i=1,\ldots,N$ with $N=2,000$, as well as the distribution functions $F$ of these values, defined as $F(U)= \# \{i \mbox{ s.t. } U_i < U \} / N$, where $U$ is any of the functions under consideration. Notice that all values $E_i$ are equal, due to the particular structure of this network. This is particularly interesting, since this centrality measure does {\em not} rank nodes differently and nonetheless, their dynamical behavior is not uniform, as shown by the successive Figure \ref{fig-dis1}, which reports the individual values $O_i,G_i,S_i,T_i$ for $i=1,\ldots,N$. We shall further pursue this observation: {\em centrality measures may {not} discriminate actual dynamical behavior.}

\begin{figure}
\centerline{\includegraphics[height=9cm,angle=270]{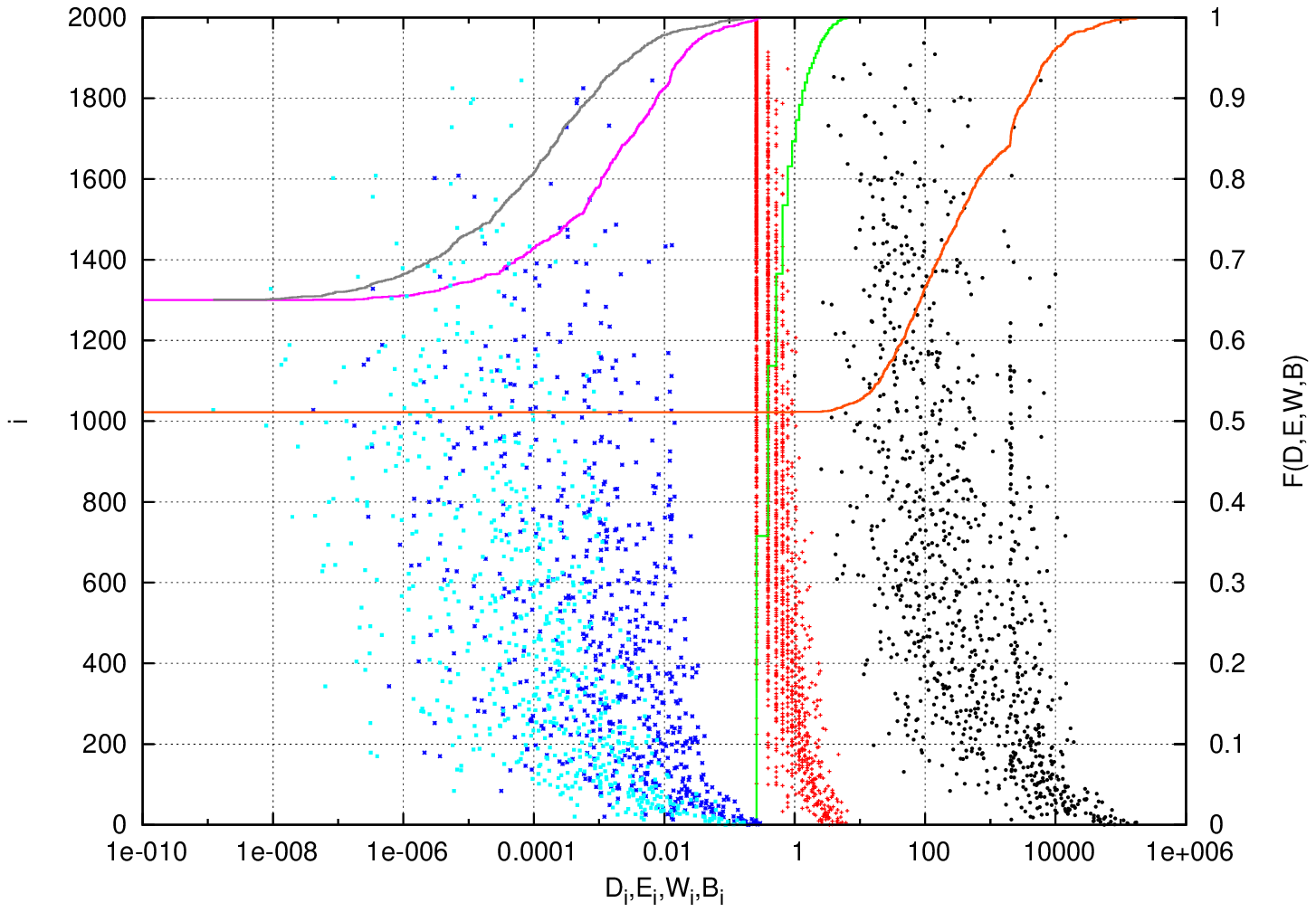}}
\caption{Statistical distribution of $D_i,E_i,W_i,B_i$ for Network B, where $D_i,E_i,W_i$ are multiplied by a constant factor. Individual values are reported as light blue dots at $(D_i,i)$ where $i$ is the node index (left vertical scale), similarly for $E_i,W_i,B_i$ (blue, red, black dots). Continuous lines (right vertical scale) colored in grey, magenta, green, and orange, for $D,E,W,B$ respectively, are the distribution functions of the collection of individual values.
}
\label{fig-dis-pb02}

\end{figure}

\begin{figure}
\centerline{\includegraphics[height=9cm,angle=270]{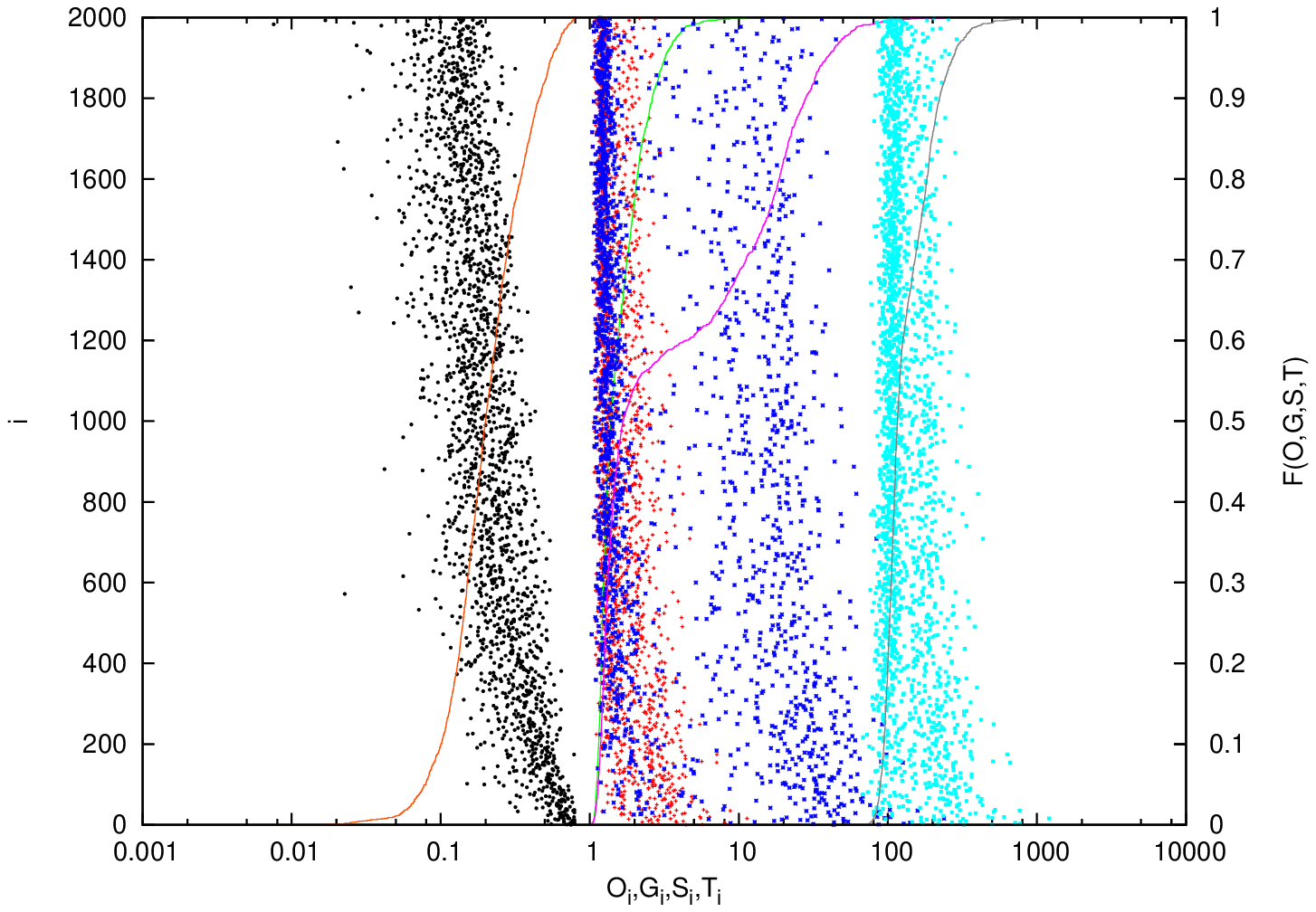}}
\caption{Statistical distribution of $O_i,G_i,S_i,T_i$ for Network B, with $\kappa=3 \; 10^{-3}$. Individual values are reported as black dots at $(O_i,i)$ where $i$ is the node index (left vertical scale), similarly for $G_i,S_i,T_i$ (red, blue, light blue dots). Continuous lines (right vertical scale) colored in  orange, green, magenta, grey, for $O,G,S,T$ respectively, are the distribution functions of the collection of individual values.
}
\label{fig-dis-pb0}
\end{figure}

The situation is vastly different when the same analysis is applied to Network B. To appreciate the content of Figures \ref{fig-dis-pb02}, \ref{fig-dis-pb0} remark that, in the construction of the network according to the Barabasi-Albert scheme, nodes generated earlier in the process, with smaller index $i$, have more connections, as seen in the distribution of red dots in Figure \ref{fig-dis-pb02} (the horizontal axis reports $W_i$, which takes non integer values because it is multiplied by a constant).

Notice that the eigenvalue centrality of many sites is null (roughly 65 \% of the total, as indicated by the magenta curve). These corresponds for instance to sites $i$ such that there exists a power $l$ such that $A^l_{ji} = 0$ for all $j$; these nodes are also characterized by a null dynamical centrality: their eviction from the network does not change the spectral radius. Some of these states are also characterized by null betweenness, such as those with no incoming links: they account for roughly half of the total.
Remark that in our implementation of the Barabasi-Albert scheme all nodes have at least one outgoing link, and for this reason they can generate cascades: for these nodes the centralities $E$, $D$ and $B$ cannot be related to this phenomenon. 

We can now investigate how the static centrality measures of a given node, plotted as dots in Figures \ref{fig-dis1b}, \ref{fig-dis-pb02} are related to the truly important dynamical indicators, corresponding to dots in Figures \ref{fig-dis1}, \ref{fig-dis-pb0}. But first, we need to understand how centrality measures and dynamical indicators are related among themselves in each family, for the two different networks under analysis. This we shall do in the next two sections.


\section{Correlations between centrality measures}
\label{sec-correcen}

We start by studying to what extent different centrality measures agree in the quantification of nodes importance, for the networks under consideration. This topic has been studied extensively in the literature \cite{iye13,ben13,be15,lu16,old19}. For the aims of this paper it is sufficient to perform this analysis numerically, for the two specific networks under consideration.

To measure this similarity we employ a statistical non-parametric quantity, the so-called Kendall $\tau$ correlation \cite{ken38}. The idea behind this correlation is to measure how two ordering of the nodes differ, when made according to increasing values of two difference centralities---say, $W_i$ and $K_i$. Equal orderings yield $\tau=1$, indicating complete agreement of the two variables; opposite ones give $\tau=-1$, intermediate values being possible. A small value of $\tau$, within statistical bounds, establishes that the null hypothesis of no correlation cannot be rejected. We apply this analysis to all pairs of centralities, labeled from ten to fifteen in the forthcoming figures, in the order $W=10,K=11,B=12,D=13,E=14,K'=15$ that will be consistently used throughout the paper.

\begin{figure*}
  \begin{center}
    \begin{tabular}{cc}
      \resizebox{60mm}{!}{\includegraphics[height=80mm, angle=0]{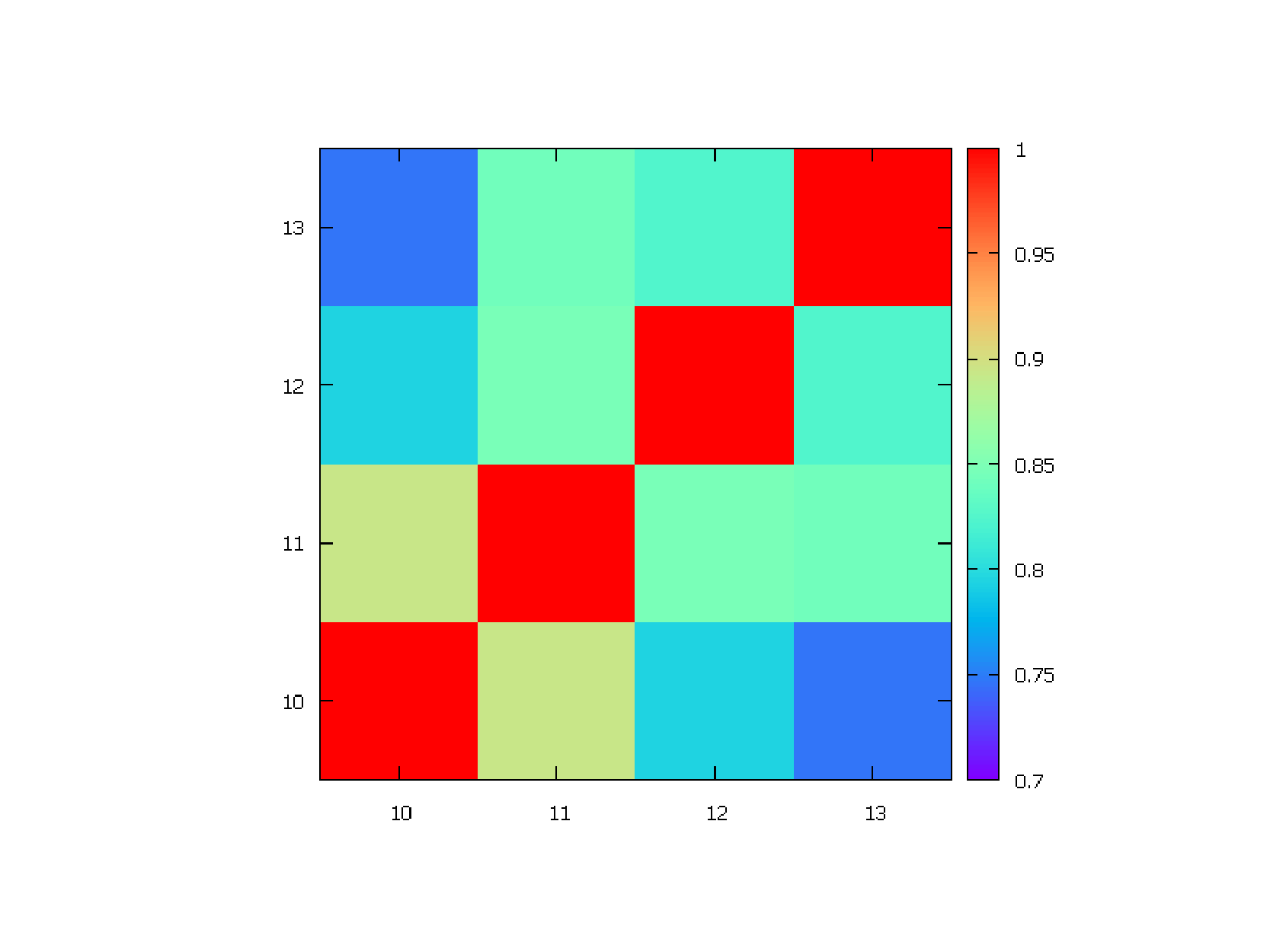}}   &
 \resizebox{40mm}{!}{\includegraphics[height=80mm, angle=0]{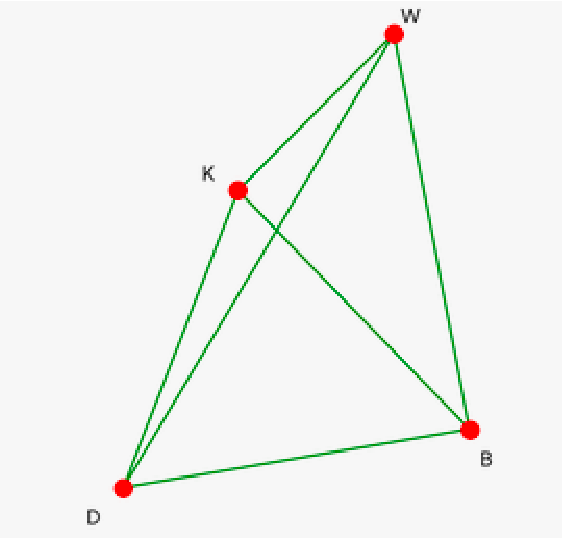}}  \\
    \end{tabular}
    \caption{Heat map of the Kendall correlation between centrality measures 10 to 13 ($W = 10, K=11, B = 12, D=13$) for Network A (left panel). See also table I and discussion in the text. Metric multi-dimensional scaling of the correlations (right panel): higher correlation values between different centralities translate into smaller distances of the corresponding labels (green lines between red dots).}
    \label{fig-neta-centr}
  \end{center}
\end{figure*}

Results for Network A are shown in the left panel of Figure  \ref{fig-neta-centr}. Here, $E$ and ${K}'$ do {\em not} appear, since the characteristic of the network imply that these vectors are both constant, and do {\em not} rank nodes.
To the contrary, indicator 10 (that is, $W$) well correlates to indicator 11, $K$---as it was to be suspected, because of their definition. In order of decreasing correlation to $W$ we then observe $K$, $B$, and $D$. In turn, $K$, which is strongly correlated to $W$ as seen, has a tighter relation than this latter to $B$ and $D$, in roughly equal measure to both. Next, $B$ has a proximity to $K$, then to $D$ and $W$. Lastly, the order of affinity of other centralities to $D$ is $K,B,W$.

It is illustrative to visualize these observations via a metric multidimensional scaling (MDS) \cite{mea92}, plotting labels as points in the plane, so to preserve the order of relative distances among them (higher correlation implies closer points) with a minimal distortion. This is done in the right panel of Figure \ref{fig-neta-centr}, which highlights the alignment of the centralities $W$, $K$ and $D$.
It is to be remarked, finally, that all the $\tau$ values are larger than $0.7$, indicating a coherent behavior of all these quantities.
In table I we plot the maximum and minimum values of $\tau$ in the set of comparisons, with the associated pairs of centralities, and the $z$-values of the correlation test.

\begin{figure*}
  \begin{center}
    \begin{tabular}{cc}
      \resizebox{60mm}{!}{\includegraphics[height=80mm, angle=0]{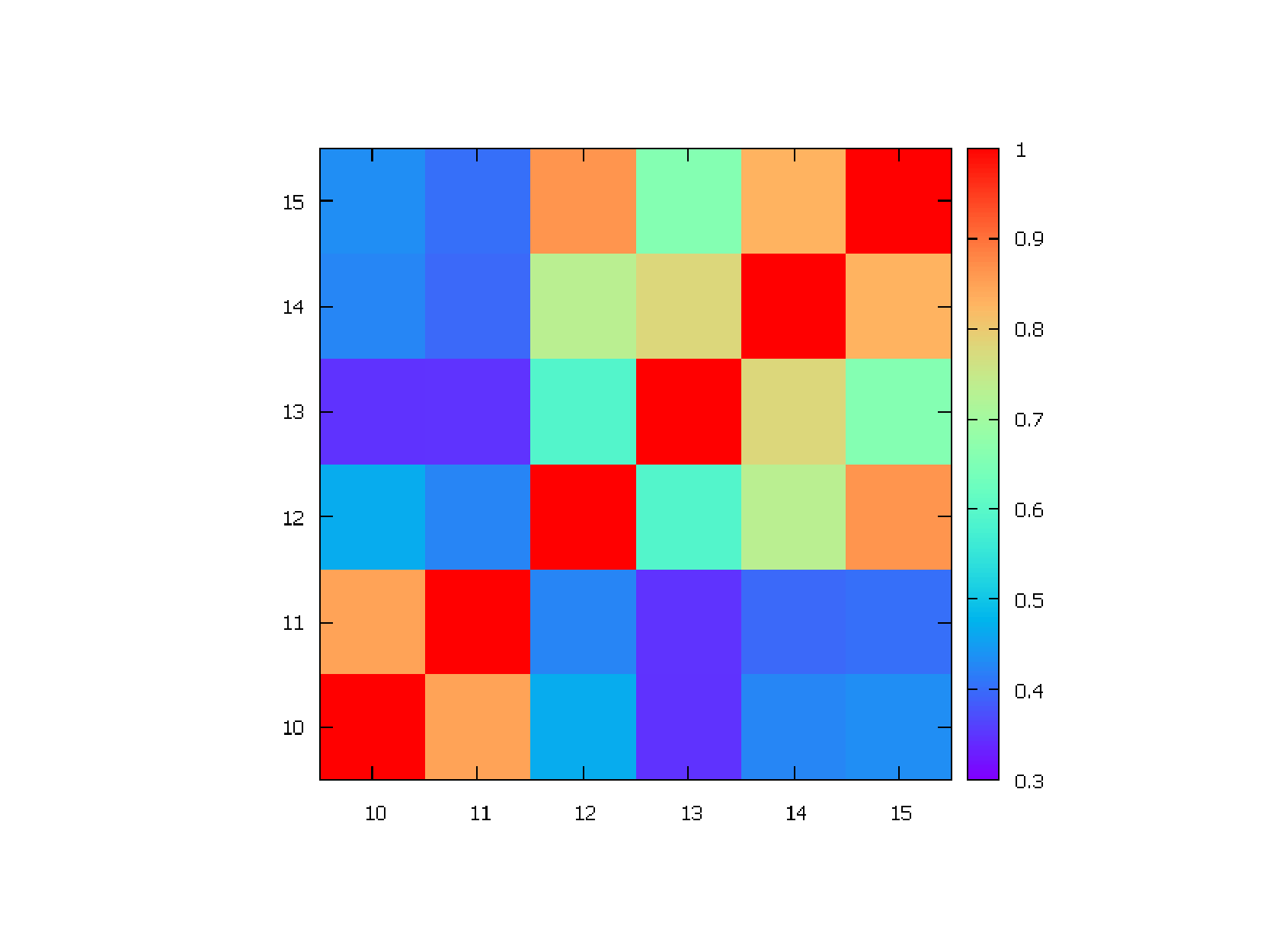}}   &
 \resizebox{40mm}{!}{\includegraphics[height=80mm, angle=0]{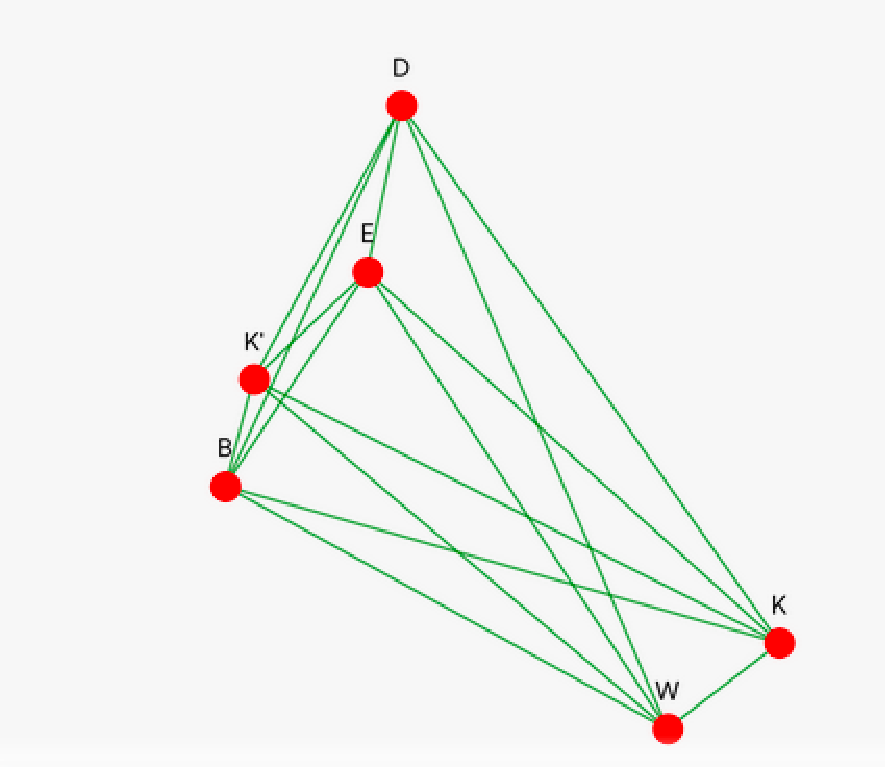}}  \\
    \end{tabular}
    \caption{Heat map of the Kendall correlation between centrality measures 10 to 15 ($W = 10, K=11, B = 12, D=13, E=14, K'=15$) for Network B (left panel) and their MDS projection (right panel). See also table I and discussion in the text.  }
    \label{fig-netb2-centr}
  \end{center}
\end{figure*}

\begin{figure*}
  \begin{center}
    \begin{tabular}{cc}
      \resizebox{60mm}{!}{\includegraphics[height=80mm, angle=0]{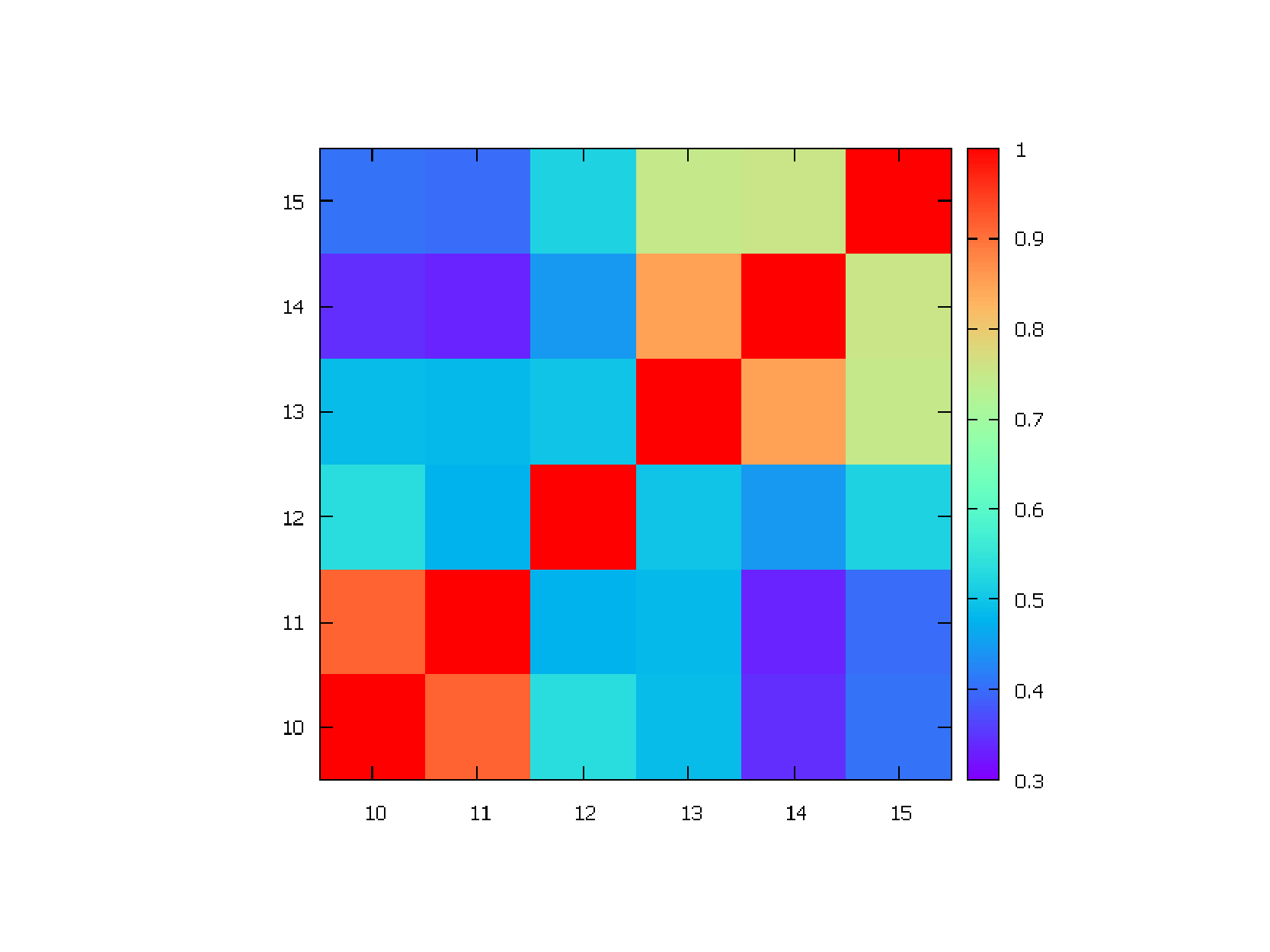}}   &
 \resizebox{40mm}{!}{\includegraphics[height=80mm, angle=0]{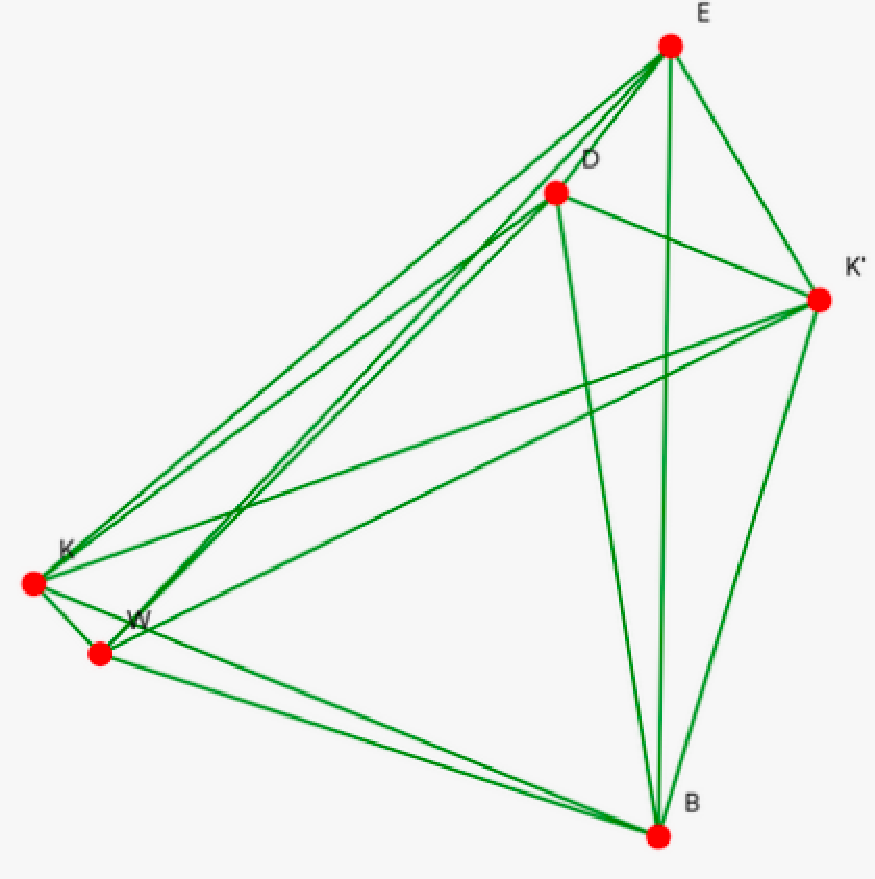}}  \\
    \end{tabular}
    \caption{Heat map of the Kendall correlation between centrality measures 10 to 15 for nodes with non-null eigenvector centrality in Network B (left) and their MDS projection (right). See also table I and discussion in the text. }
    \label{fig-netb-centrp}
  \end{center}
\end{figure*}

The same procedure has been followed to produce the data in Figure \ref{fig-netb2-centr}, referring to Network B. We still observe a strong correlation of $W$ and $K$, rather separated from a second cluster, where $B, {K'}, E$ and $D$ are aligned, in that order.
Recall that many nodes in Network B have null eigenvector centrality $E_i$. If we do not consider such nodes in the statistical analysis, we obtain the correlations presented in Figure \ref{fig-netb-centrp}. The most relevant effect of this selection is that $B$ is no more in the previous cluster, but is separated from both groups, and the same holds to a lesser extent also for $E$. This could perhaps be explained by the fact that in the case of Figure \ref{fig-netb2-centr} correlations among $B,E$ and $D$ were partly induced by the fact that many nodes share null values of these centralities.

\section{Correlations between dynamical indicators}
\label{sec-corredin}

\begin{figure*}
  \begin{center}
    \begin{tabular}{cc}
      \resizebox{60mm}{!}{\includegraphics[height=80mm, angle=0]{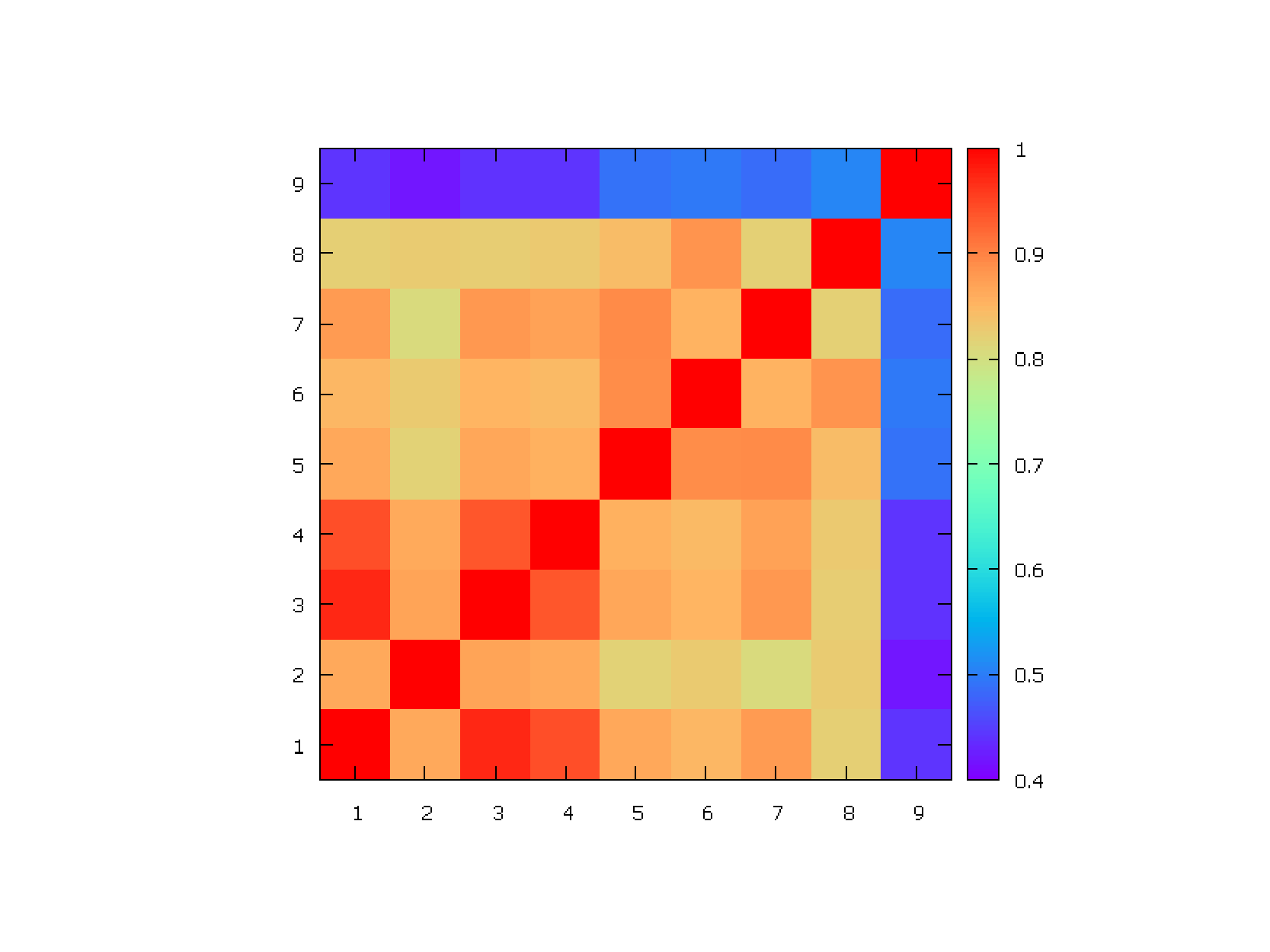}}   &
 \resizebox{60mm}{!}{\includegraphics[height=80mm, angle=0]{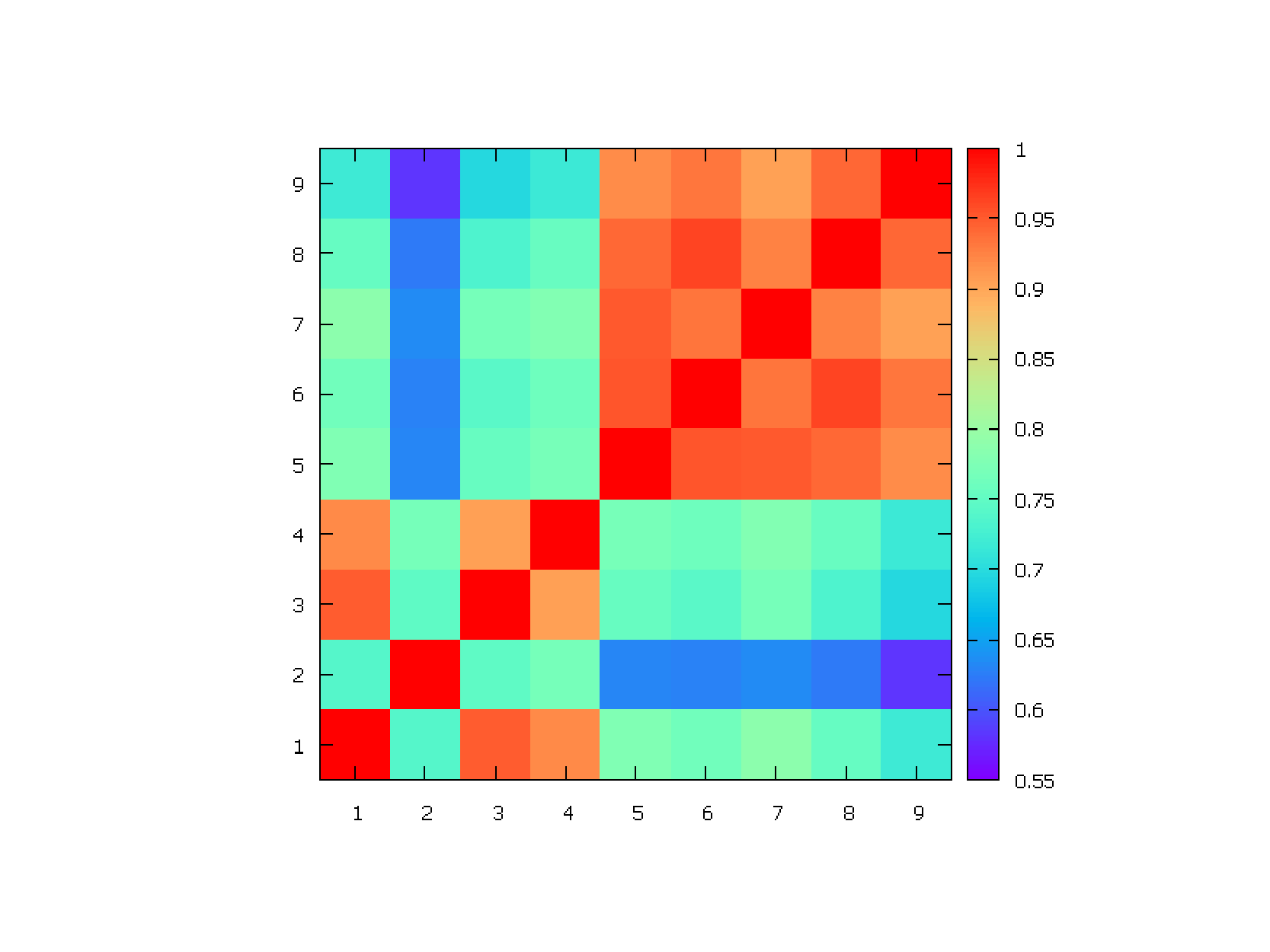}}  \\
    \end{tabular}
    \caption{Heat map of the Kendall correlation between the dynamical indicators 1 to 9 labeled in the text. The left panel refers to Network A with $\kappa = 4.5 \; 10^{-3}$, the right panel to $\kappa = 5 \; 10^{-3}$. See also table I and discussion in the text. }
    \label{fig-neta-vark}
  \end{center}
\end{figure*}

\begin{figure*}
  \begin{center}
    \begin{tabular}{cc}
      \resizebox{60mm}{!}{\includegraphics[height=80mm, angle=0]{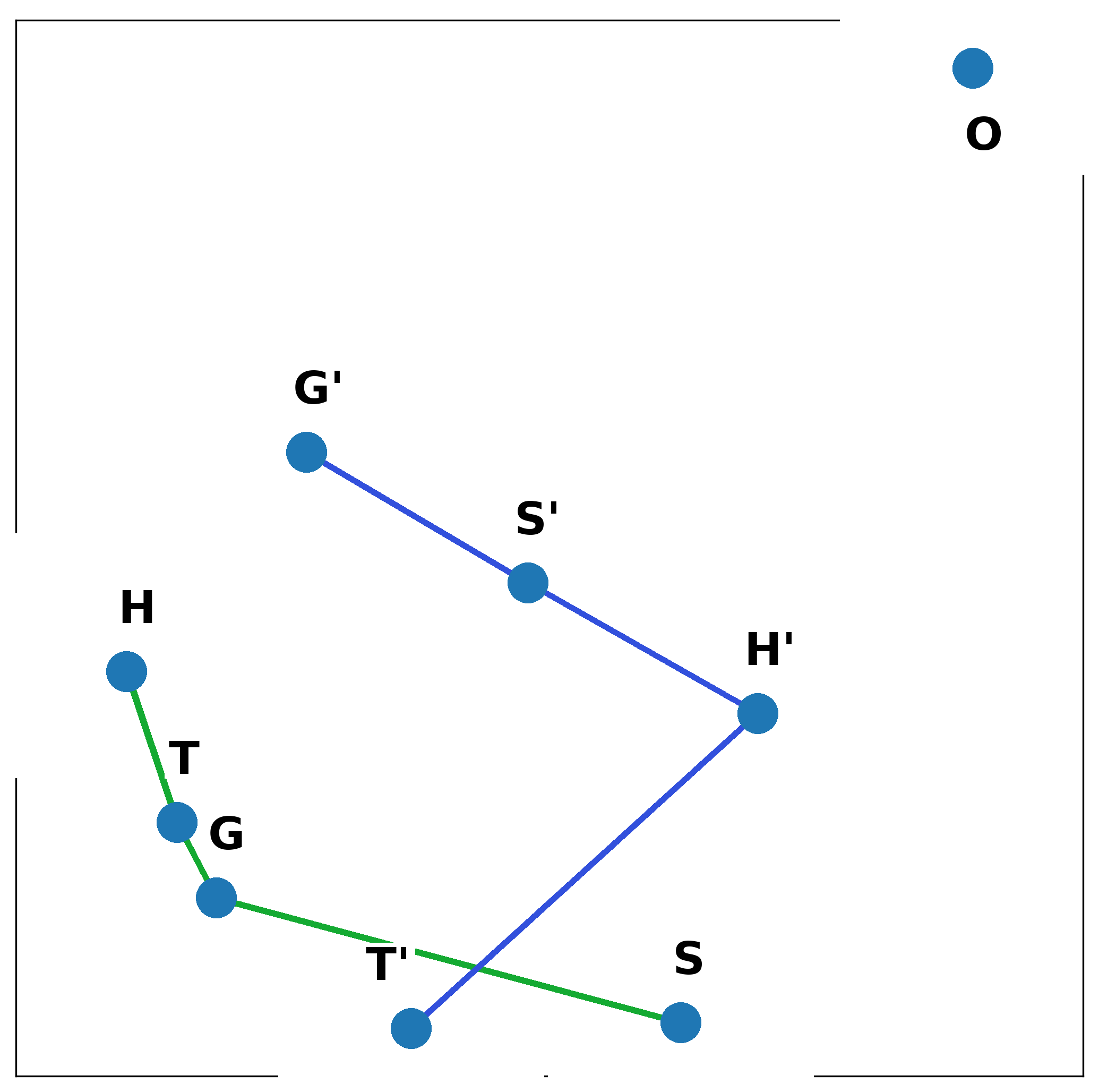}}   &
 \resizebox{60mm}{!}{\includegraphics[height=80mm, angle=0]{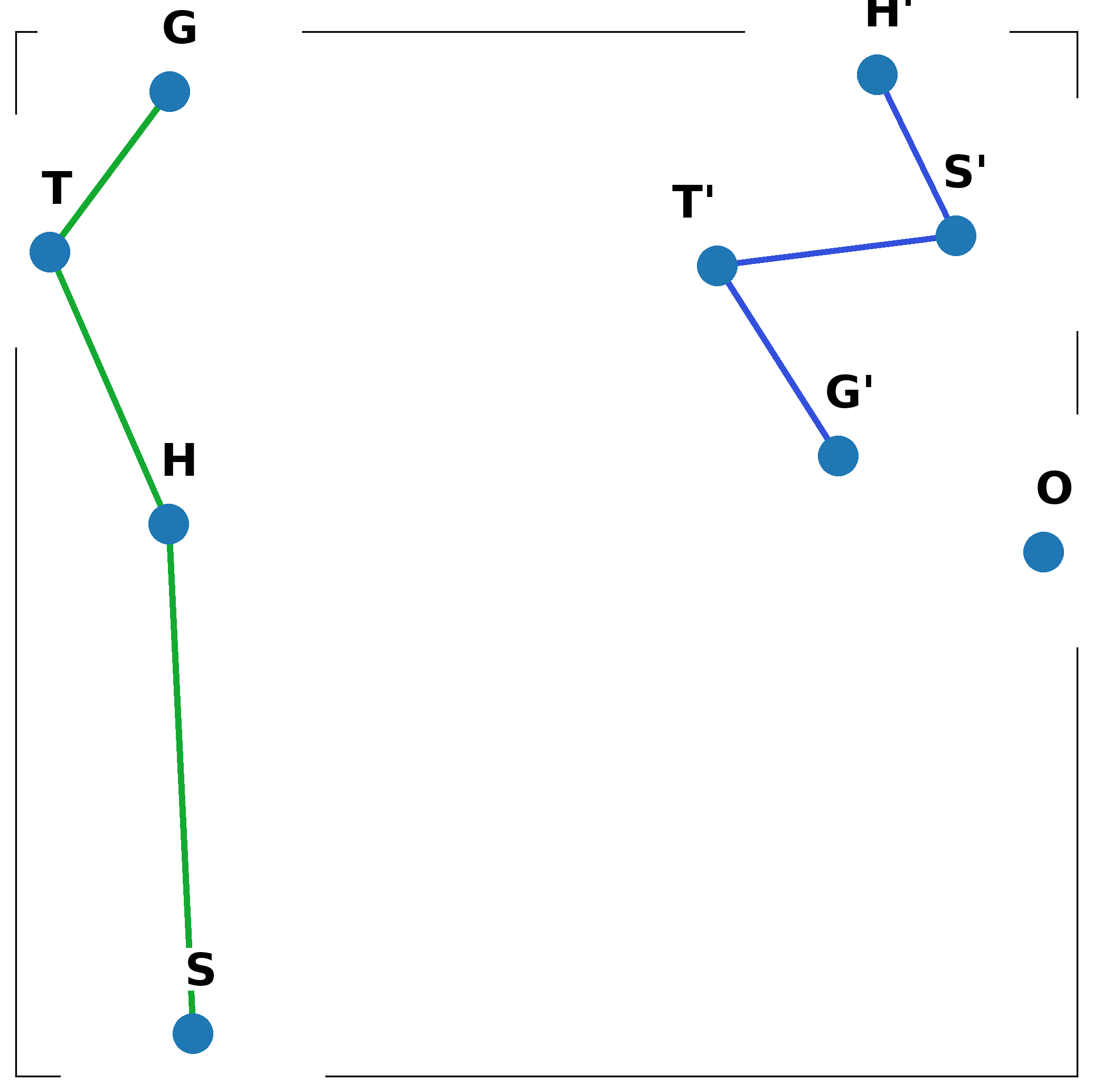}}  \\
    \end{tabular}
    \caption{MDS map for the data in Figure \ref{fig-neta-vark}. The left panel refers to Network A with $\kappa = 4.5 \; 10^{-3}$, the right panel to $\kappa = 5 \; 10^{-3}$. See also table I and discussion in the text. Dynamical indicators $G,S,T,H$ comprise cluster $\cal A$,  $G',S',T',H'$ cluster $\cal T$, $O$ is a singleton whose relative position to $\cal A$ and $\cal T$  in the two frames varies. }
    \label{fig-neta-vark2}
  \end{center}
\end{figure*}

We now study the relation of the dynamical indicators among themselves, labeled as $G=1, S=2, T=3, H=4, G'=5, S'=6, T'=7, H'=8, O=9$.
We start by considering Network A at two different values of $\kappa$, one at and one above criticality.
In Figure  \ref{fig-neta-vark} we report the color map of the correlations of the dynamical indicators. The associated MDS maps are presented in Figure  \ref{fig-neta-vark2}.
Recall that indicators number 1 to 4 (that is, $G,S,T,H$) are the {\em average values} of these physical quantities computed on the set of {finite cascades}: we collectively denote them by $\cal A$, at difference with indicators number 5 to 8 ($G',S',T',H'$), denoted by $\cal T$ here and in the following, which are the probabilities of the right {\em tails} of the corresponding distributions, computed {including infinite cascades}.
It is observed in the left panel that $G,S,T,H$ well correlate among themselves, as $G',S',H'$  also do. Correlations among these two groups is significant, while $O$ (indicator 9) weakly correlates to both $\cal A$ and $\cal T$, although more to the second group. $T'$ is here an exception, being well correlated to $G$ and $S$ in group $\cal A$.

The situation changes when the value of $\kappa$ is above the critical threshold: in the right panel of Figures  \ref{fig-neta-vark}, \ref{fig-neta-vark2} cluster $\cal A$ appear less correlated than before to $\cal T$, whose variables, to the contrary, well correlate among themselves and to $O$. The indicator $S$ presents an anomaly, probably due to the fact that above criticality cascades have an exponentially decaying distribution (see Figure 14 in \cite{manxx}). Figure \ref{fig-neta-vark2} reports the same data via MDS projections.

\begin{figure*}
  \begin{center}
    \begin{tabular}{cc}
    \resizebox{60mm}{!}{\includegraphics[height=80mm, angle=0]{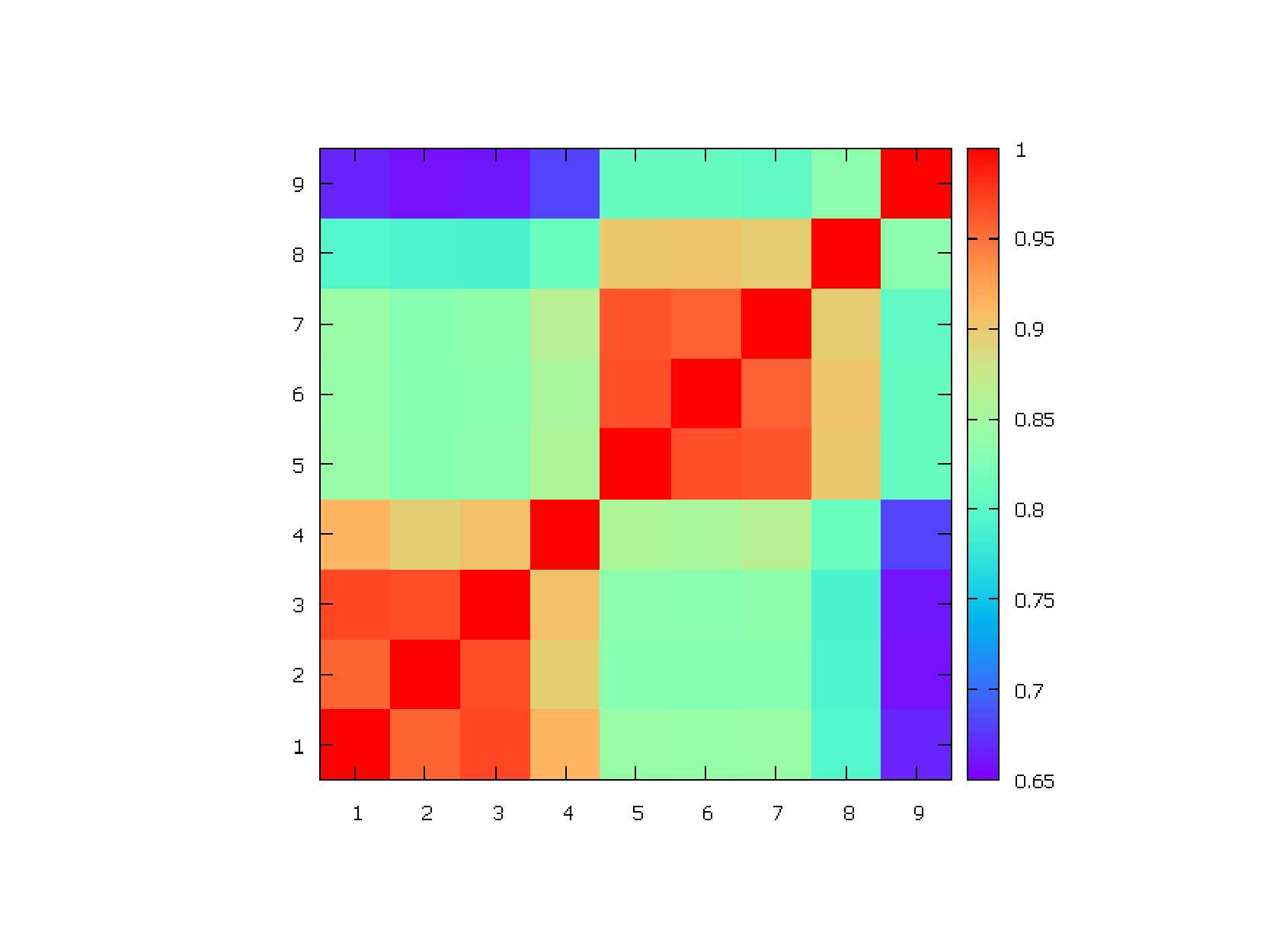}} &
      \resizebox{45mm}{!}{\includegraphics[height=80mm, angle=0]{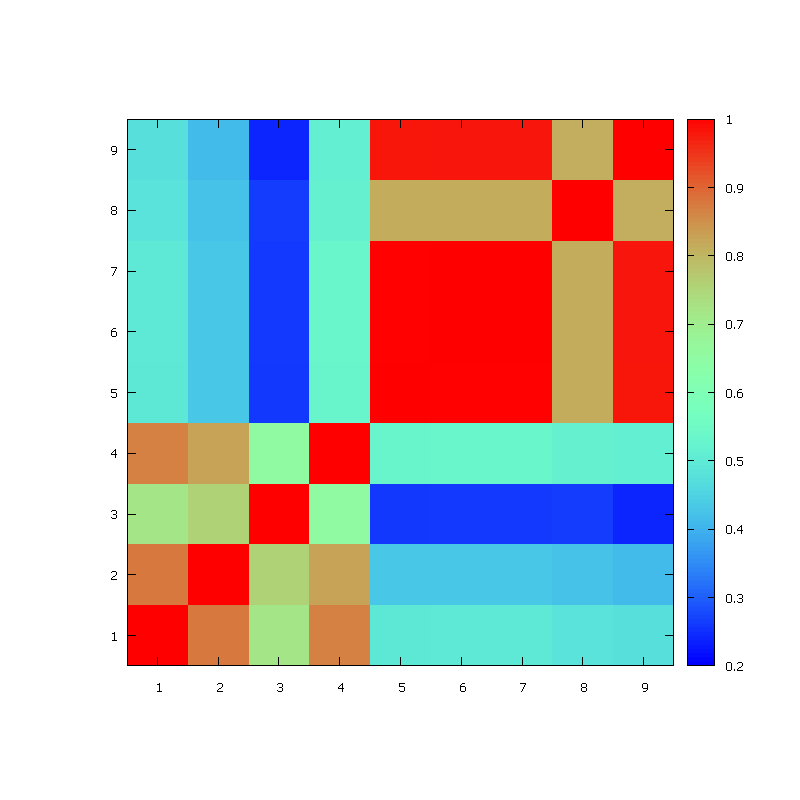}}   \\
    \end{tabular}
    \caption{Heat map of the Kendall correlation between the dynamical indicators 1 to 9 labeled in the text. The left panel refers to Network B with $\kappa = 2.25 \; 10^{-3}$, the right panel to $\kappa = 3 \; 10^{-3}$. See also table I and discussion in the text. Only nodes with positive $E_i$ have been considered. Threshold values have been set here to $\theta_G=2, \theta_S=18,\theta_T=180,\theta_H=2$.}
    \label{fig-netb-vark}
  \end{center}
\end{figure*}

\begin{figure*}
  \begin{center}
    \begin{tabular}{cc}
      \resizebox{60mm}{!}{\includegraphics[height=80mm, angle=0]{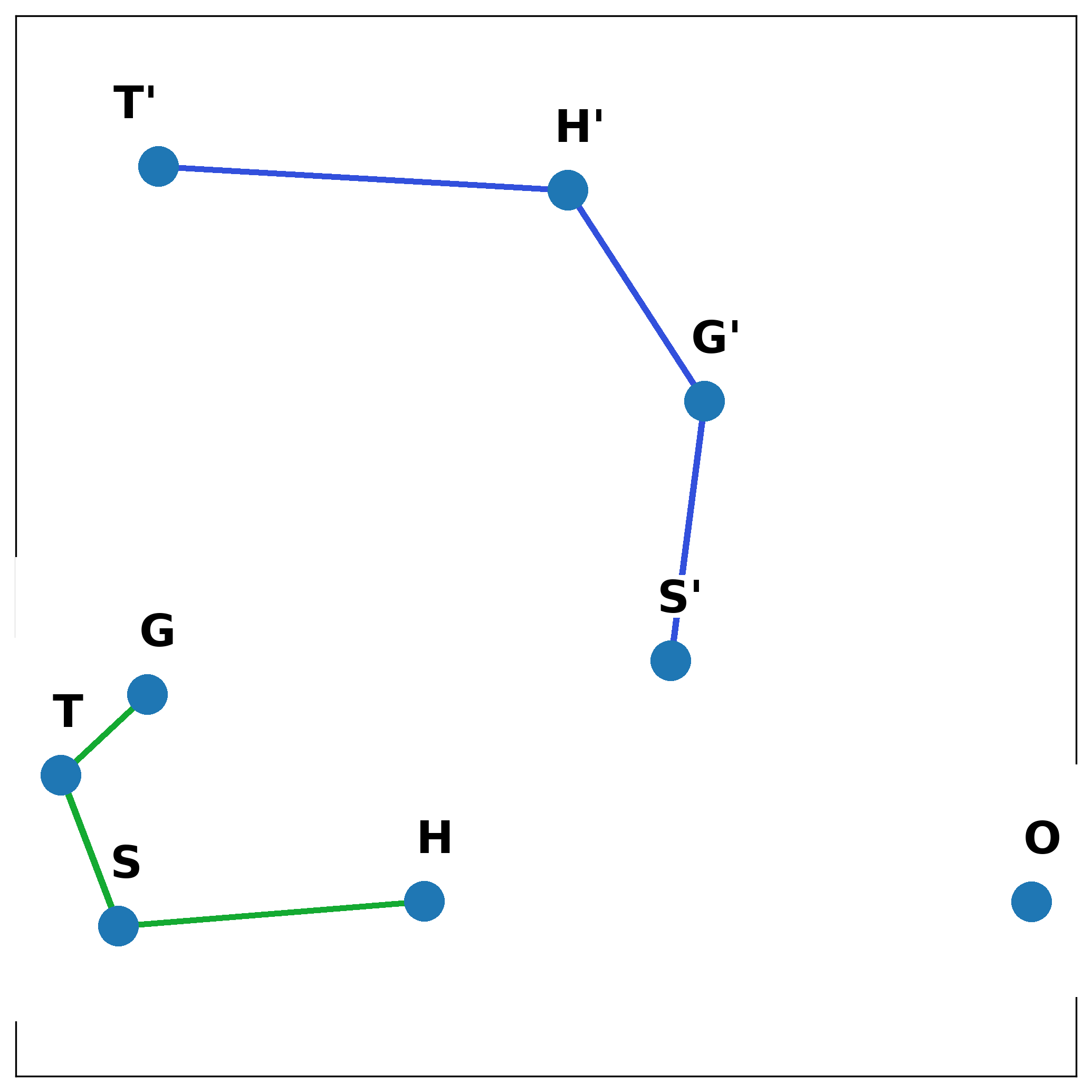}}   &
 \resizebox{60mm}{!}{\includegraphics[height=80mm, angle=0]{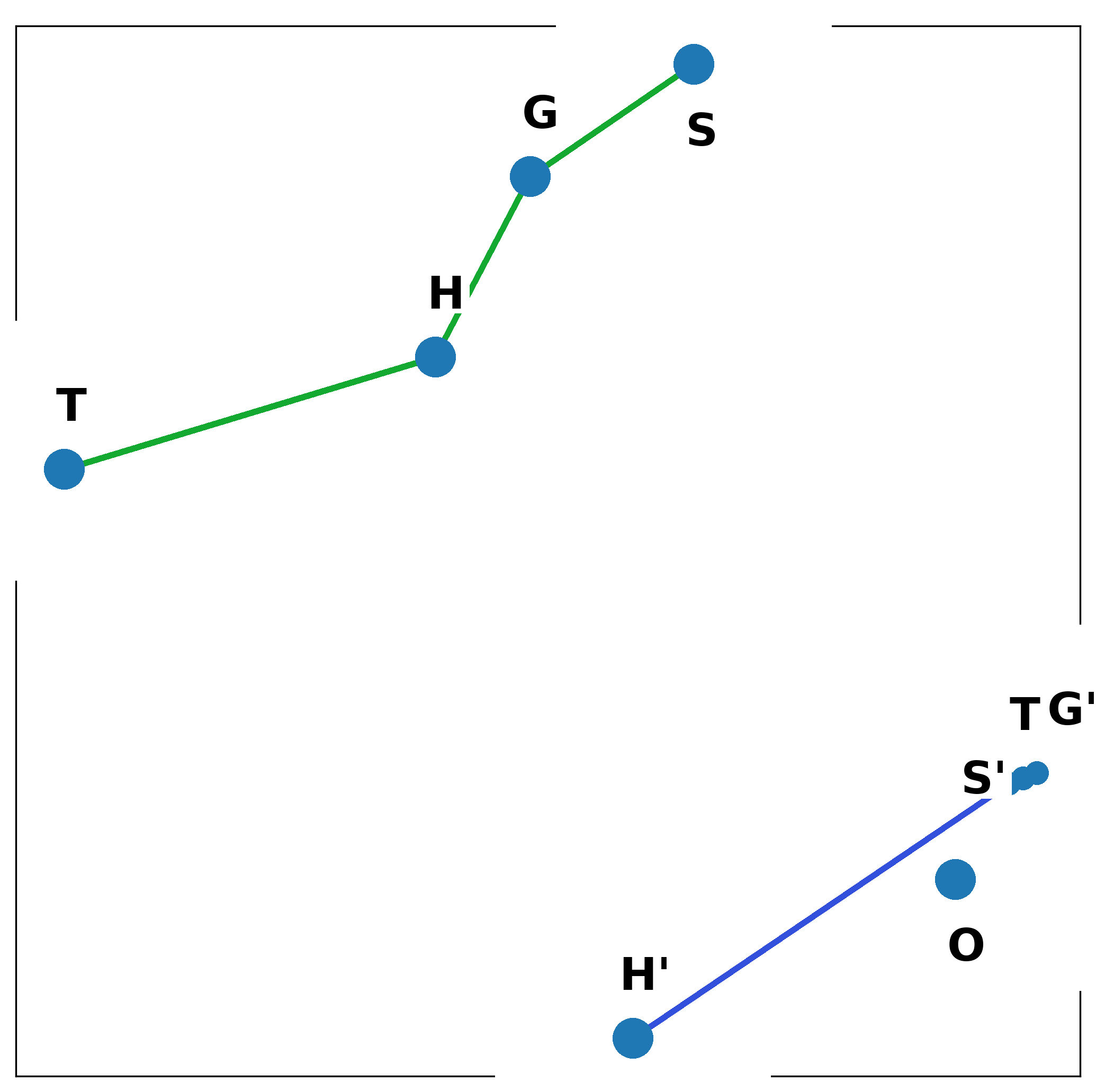}}  \\
    \end{tabular}
    \caption{MDS map for the data in Figure \ref{fig-netb-vark}. The left panel refers to Network B with $\kappa = 2.25 \; 10^{-3}$, the right panel to $\kappa = 3 \; 10^{-3}$. See also table I and discussion in the text. Threshold values have been set here to $\theta_G=2, \theta_S=18,\theta_T=180,\theta_H=2$.}
    \label{fig-netb-vark2}
  \end{center}
\end{figure*}

A similar behavior is found in the case of Network B, shown in Figures \ref{fig-netb-vark}, \ref{fig-netb-vark2}, considering only nodes with positive values of $E_i$. For a low  value of the coupling constant $\kappa$, cluster $\cal A$ is strongly correlated, while $\cal T$ is not and also $O$ stays far away from this latter; in the opposite case $\cal T$ and $O$ are tightly linked.

\section{Correlations between centrality measures and dynamical indicators}
\label{sec-corremix}

\begin{figure}
\centerline{\includegraphics[height=9cm,angle=270]{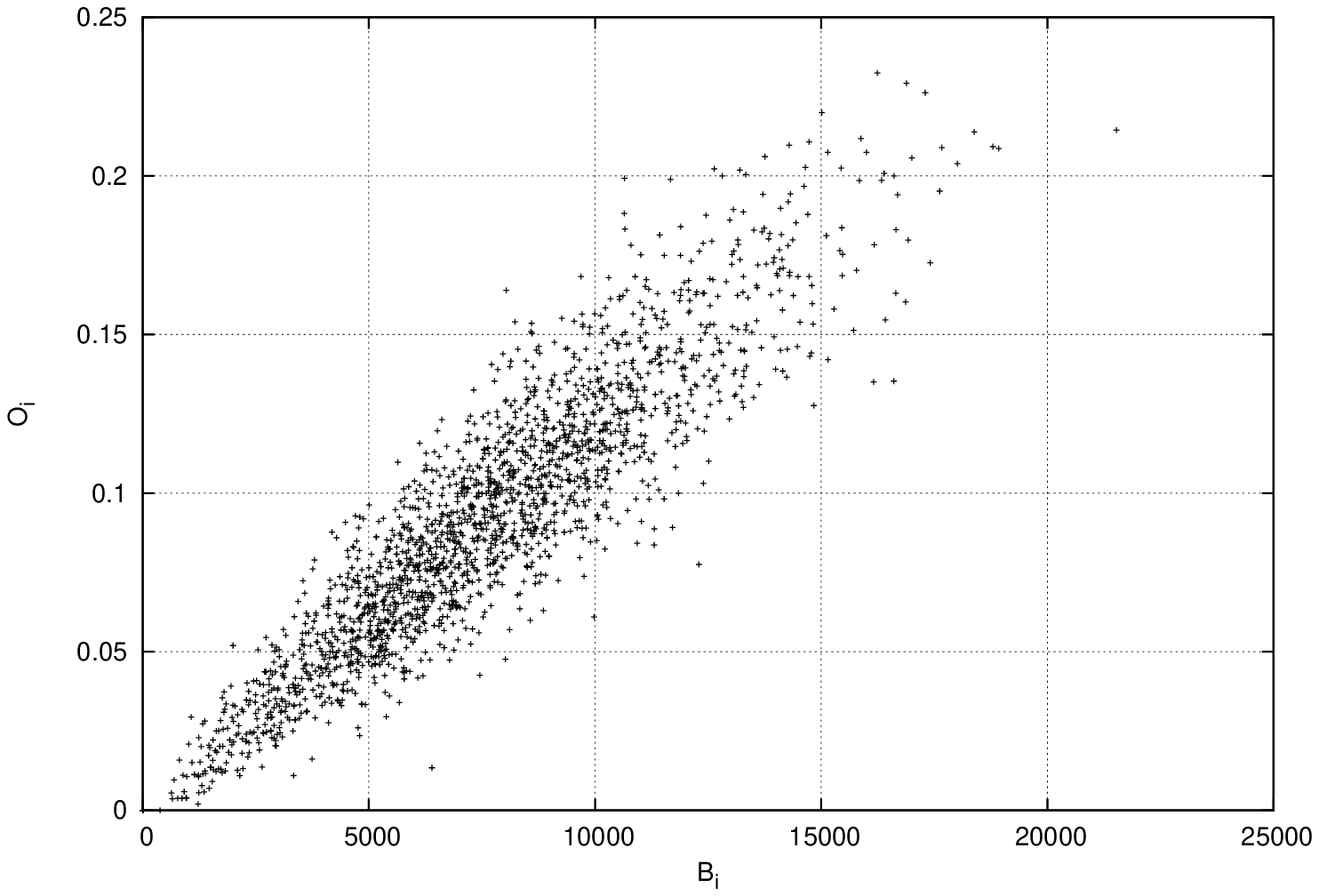}}
\caption{Plot of the individual values $O_i$ versus $B_i$, for Network A, with $\kappa=5 \; 10^{-3}$. Computing the $\tau$ statistic yields 1,744,298 concordant pairs, 254,207 discordant pairs, correcting for ties provides $\tau=.74$ and the $z$-value $49.9$. Similar graphs can be produced for all pairs of variables.
}
\label{fig-na-oivsbi}
\end{figure}

We now focus on the relations between static measures ({\em i.e.} classical centralities) and the dynamical indicators introduced in this paper.
We start from an example: in Figure \ref{fig-na-oivsbi} we plot the individual values $O_i$ (the fraction of infinite cascades stemming from the excitation of node $i$) versus node betweenness $B_i$, for Network A, with $\kappa=5 \; 10^{-3}$. It is evident that betweenness is positively correlated to the dynamical behavior: we find in fact that $\tau=.74$ and the $z$-value of this statistic is $z=49.9$ that gives further evidence beyond the visual observation.
%

\begin{figure*}
  \begin{center}
    \begin{tabular}{cc}
     \resizebox{60mm}{!}{\includegraphics[height=100mm, angle=0]{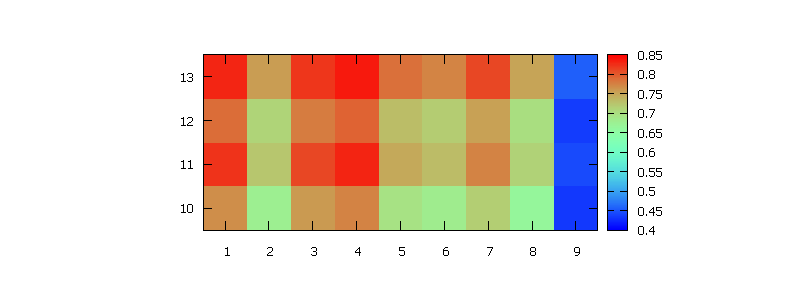}}   &
 \resizebox{60mm}{!}{\includegraphics[height=100mm, angle=0]{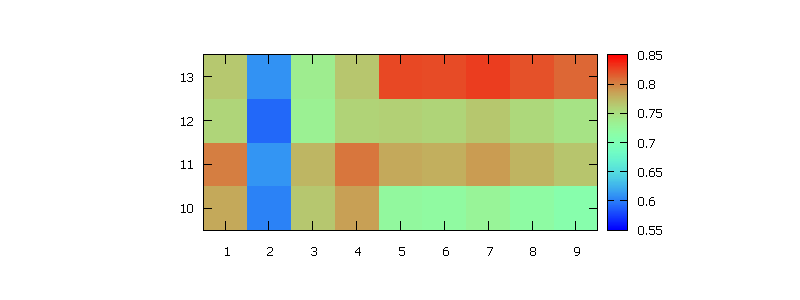}}  \\
    \end{tabular}
    \caption{Heat map of the Kendall correlation between the quantities labeled in the text. The left panel refers to Network A with $\kappa = 4.5 \; 10^{-3}$, the right panel to $\kappa = 5 \; 10^{-3}$. See also table I and discussion in the text. }
    \label{fig-neta-vark22}
  \end{center}
\end{figure*}

\begin{figure*}
  \begin{center}
    \begin{tabular}{cc}
      \resizebox{60mm}{!}{\includegraphics[height=80mm, angle=0]{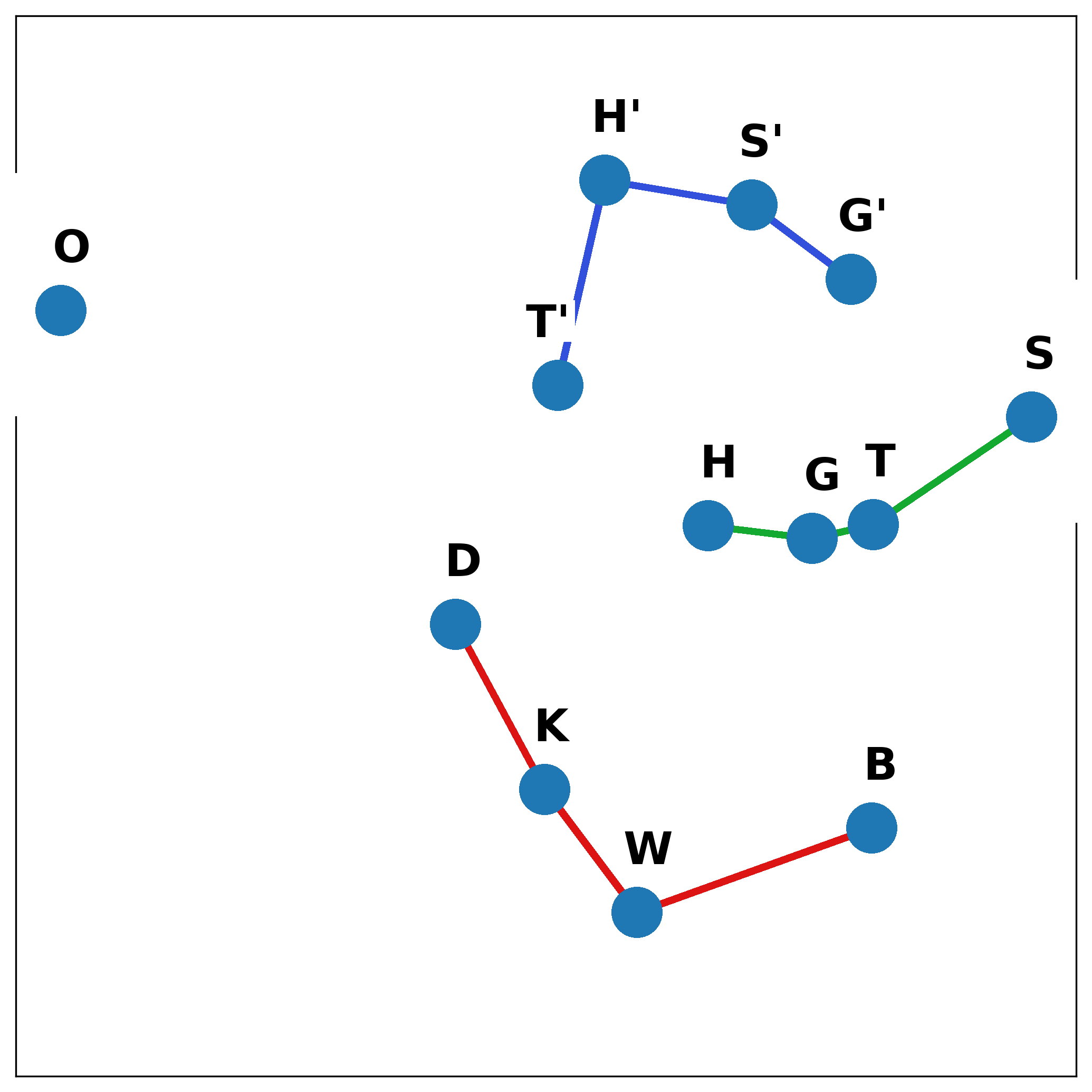}}   &
 \resizebox{60mm}{!}{\includegraphics[height=80mm, angle=0]{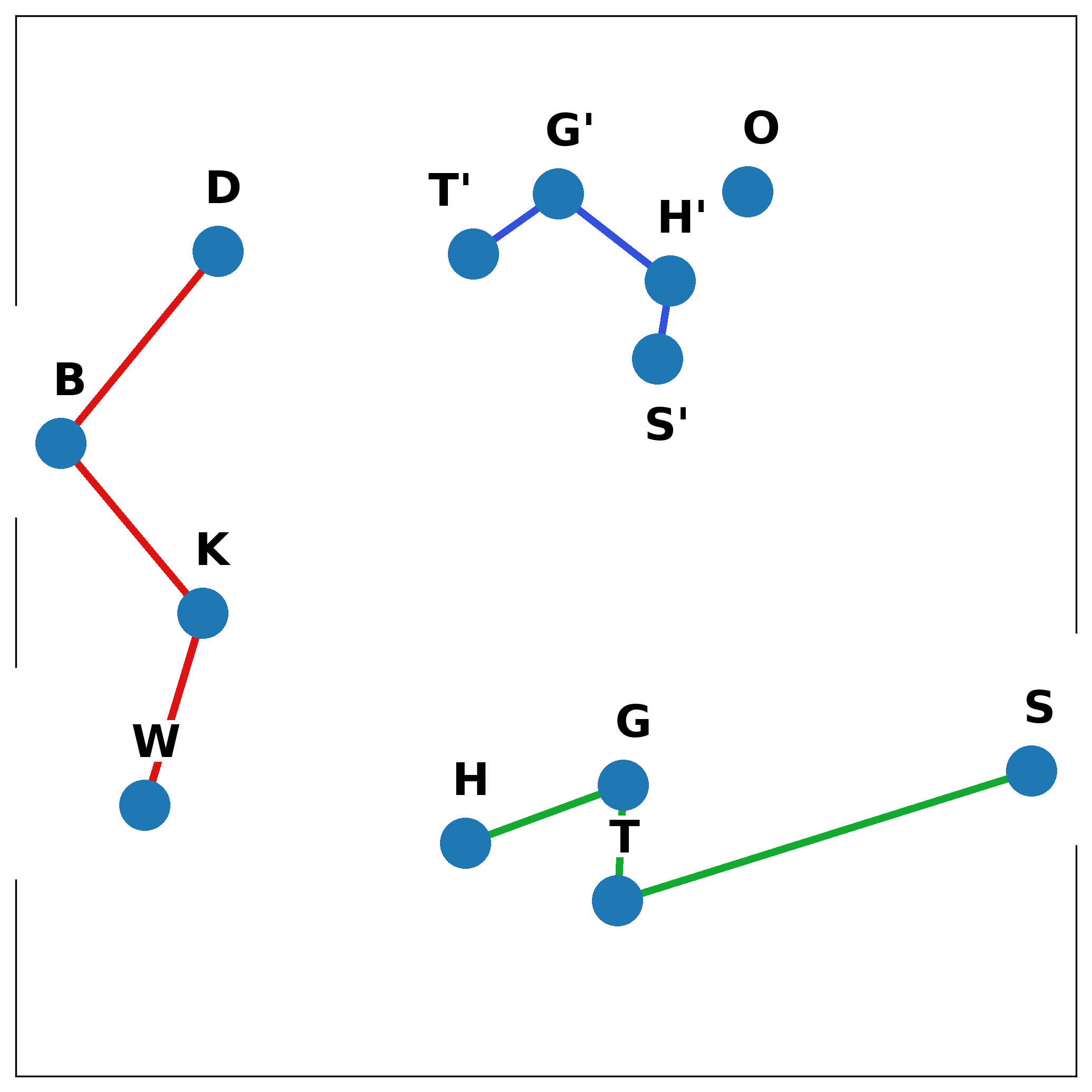}}  \\
    \end{tabular}
    \caption{MDS map for the data in Figure \ref{fig-neta-vark22}. The left panel refers to Network A with $\kappa = 4.5 \; 10^{-3}$, the right panel to $\kappa = 5 \; 10^{-3}$. See also table I and discussion in the text. }
    \label{fig-neta-vark23}
  \end{center}
\end{figure*}

\begin{figure*}
  \begin{center}
    \begin{tabular}{cc}
      \resizebox{60mm}{!}{\includegraphics[height=80mm, angle=0]{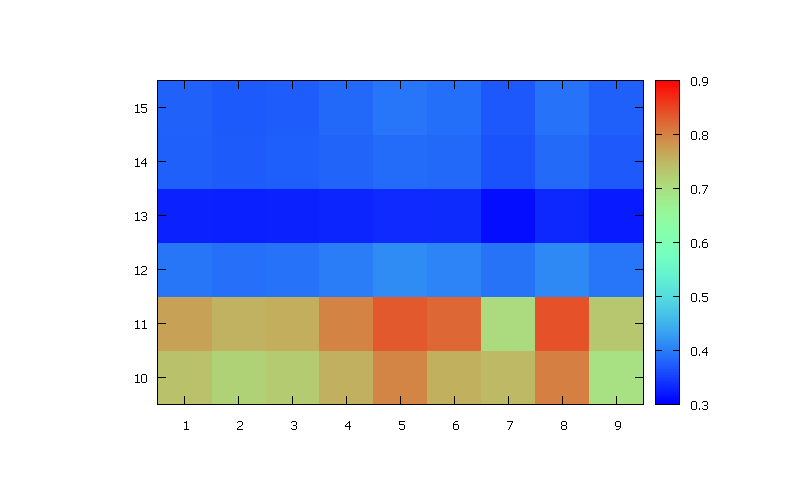}}   &
  \resizebox{60mm}{!}{\includegraphics[height=80mm, angle=0]{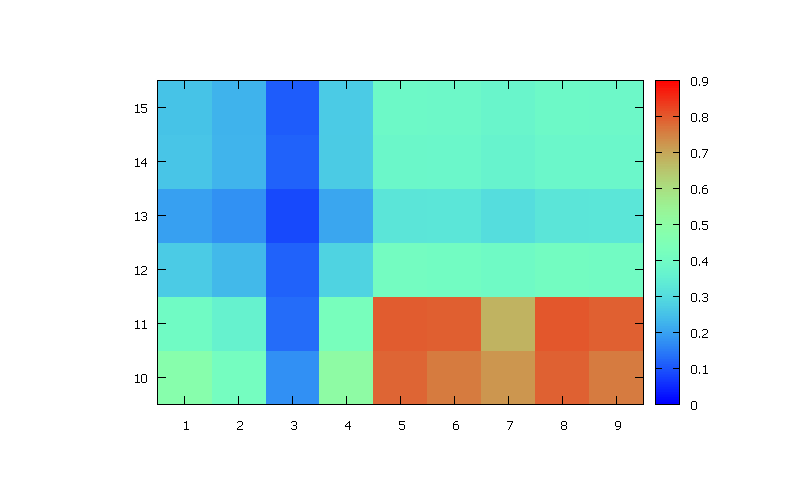}}  \\
    \end{tabular}
    \caption{Heat map of the Kendall correlation between all indicators (static and dynamic) labeled in the text. The left panel refers to Network B with $\kappa = 2.25 \; 10^{-3}$, the right panel to $\kappa = 3 \; 10^{-3}$. See also table I and discussion in the text. All sites have been considered. Threshold values have been set here to $\theta_G=2, \theta_S=18,\theta_T=180,\theta_H=2$. }
    \label{fig-netb-all}
  \end{center}
\end{figure*}

\begin{figure*}
  \begin{center}
    \begin{tabular}{cc}
 %
 \resizebox{60mm}{!}{\includegraphics[height=80mm, angle=0]{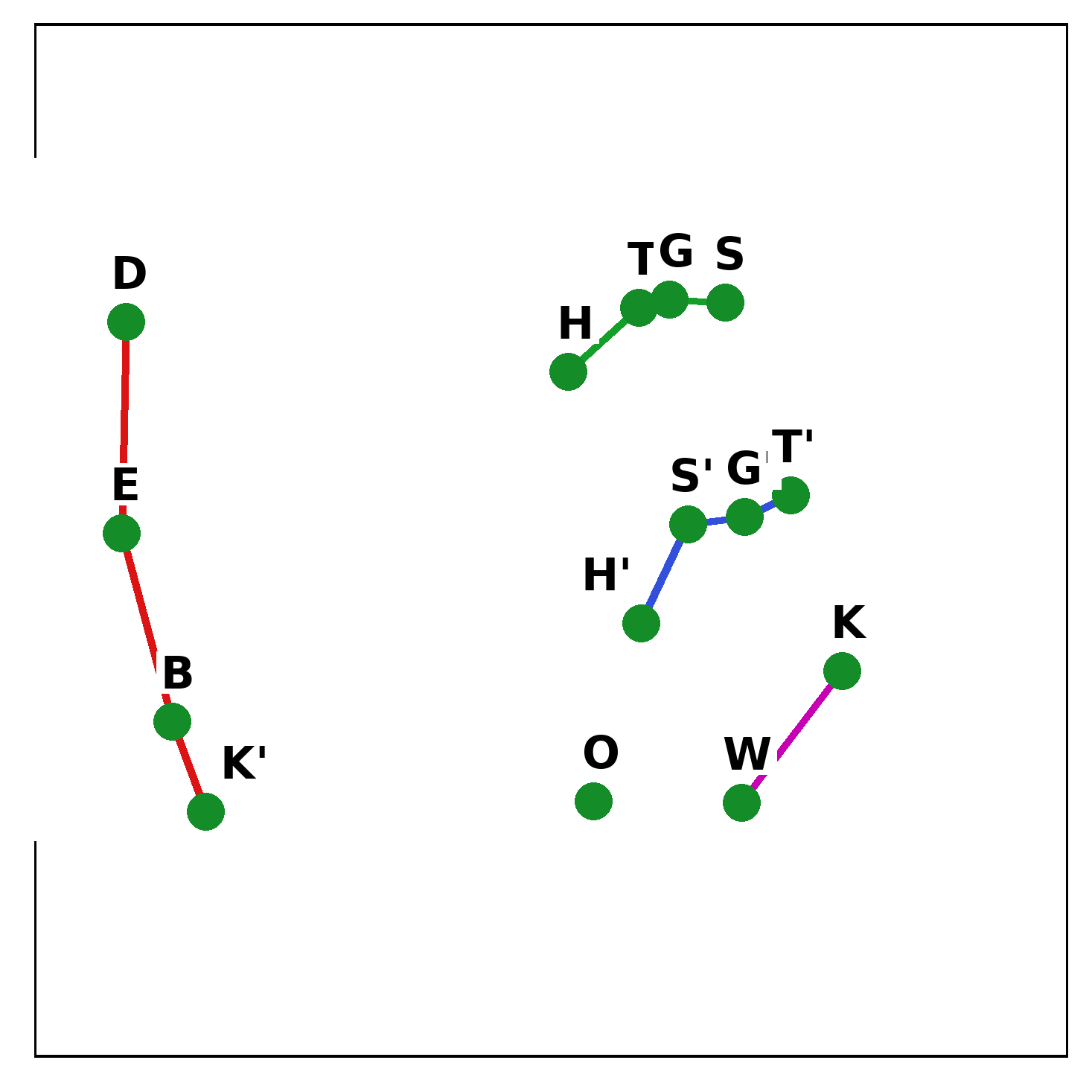}}   &
 \resizebox{60mm}{!}{\includegraphics[height=80mm, angle=0]{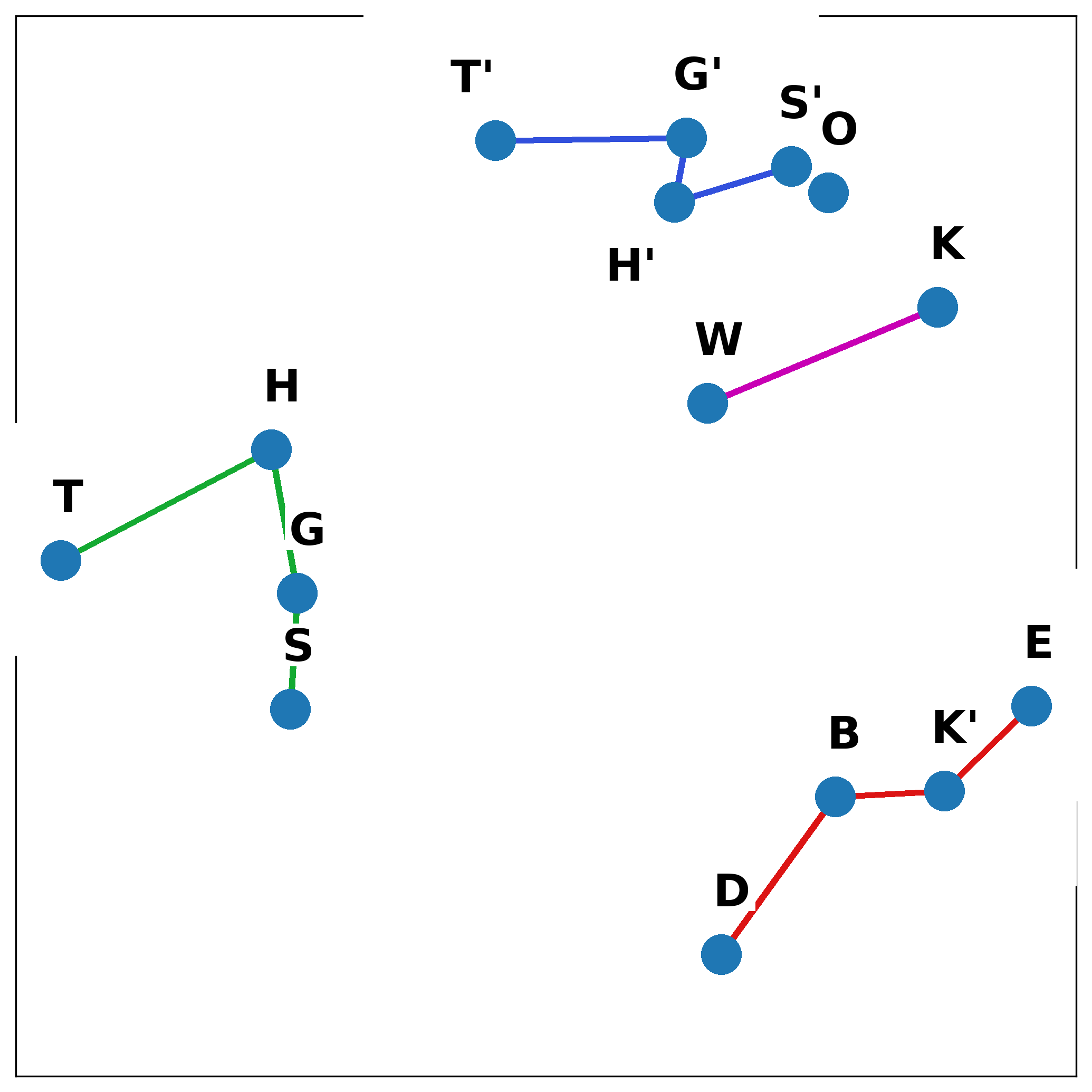}}  \\
    \end{tabular}
    \caption{MDS map for the data in Figure \ref{fig-netb-all}. The left panel refers to Network B with $\kappa = 2.25 \; 10^{-3}$, the right panel to $\kappa = 3 \; 10^{-3}$. See also table I and discussion in the text. Threshold values have been set here to $\theta_G=2, \theta_S=18,\theta_T=180,\theta_H=2$.}
    \label{dist-netb-all}
  \end{center}
\end{figure*}

We can perform the same analysis for all pair correlations between the fifteen variables under study and plot the results using the representations employed before.
We start from Network A, Figures \ref{fig-neta-vark22}, \ref{fig-neta-vark23} to continue with Network B, Figures \ref{fig-netb-all}, \ref{dist-netb-all}.

While the full information is contained in the heat maps and MDS projection somehow reduce it, these latter are more useful to draw conclusions, for they show clearly how variables cluster and their reciprocal and global relations. A word of caution must be said here: the attentive reader will certainly notice that the shape and relative positions of clusters in the figure of this Section are distorted with respect to those, of the same clusters, appearing in the previous sections, albeit being related to the same pair correlations: compare for instance clusters $\cal A$ and $\cal T$ in the left panel of Figure \ref{fig-neta-vark2} and of Figure \ref{fig-neta-vark23}. This is not an error, but the fact that in the latter the MDS projection also takes into account the role of centrality measures and provides a synthetic picture of the relations among {\em all} the variables under investigation. Notice however that the analysis in the next section will not be restricted to two-dimensional projections.

Let us therefore start by commenting Figure \ref{fig-neta-vark23}, left panel, related to Network A in the critical regime. Three clusters and an outsider are evident. The first cluster, linked by red segments, comprises the four centralities ${\cal C} = D,K,W,B$. It is near a second cluster, linked in green: ${\cal A} = H,G,T,S$ composed of the average indicators, while a third cluster contains the tail probabilities ${\cal T} = H',G',S',T'$ connected by blue lines. Strong correlations join first to second, and second to third clusters. We can sum up these observations in the scheme
\[
   {\cal C} \leftrightarrow {\cal A} \leftrightarrow {\cal T}
\]
The dynamical indicator $O$ is a singleton, far from all previous cluster, reflecting the fact that infinite cascades happen with small frequency at the critical point. 

The right panel in Figure \ref{fig-neta-vark23}, for supercritical dynamics, shows that $\cal C$ variables (red), $\cal A$ (green) and $\cal T$ variables (blue) again cluster, but now $O$ is seen to caucus with $\cal T$. The static centralities $\cal C$ are in proximity of both $\cal A$ and $\cal T$, meaning that they can be used to predict the two sets of quantities equally well: we shall render this statement quantitative momentarily.

In the case of Network B two more static centralities can be computed, $E$ and $K'$, that are absent for Network A. We immediately notice in Figure \ref{dist-netb-all} that a fourth cluster $\cal W$ appears, comprising the centrality measures $W$ and $K$, linked by a magenta segment, while $E$ and $K'$ have joined cluster $\cal C$ (red), composed now of $D,E,B,K'$. Probability of infinite cascades $O$ is consistently close to the $\cal T$ group (blue).
For low coupling $\kappa$ clusters are organized as in the left panel of Figure \ref{dist-netb-all}: $\cal C$ is remotest from all, while $\cal A$, $\cal T$, and $\cal W$ follow in that order:
\[
   {\cal C} \leftrightarrow [ {\cal A} \leftrightarrow {\cal T} \leftrightarrow {\cal W} \leftrightarrow O].
\]
It appears that the classical centralities $\cal W$ are most suited to correlate with the tail indicators.
This is also the case of large coupling, shown in the right panel of the figure. Here $\cal W$ and $\cal T$ are strongly correlated, while $\cal A$ and $\cal C$ are remote from these and between themselves.
The dynamical interpretation is straightforward: above threshold finite cascades have a fast decaying statistic \cite{manxx} that is less indicative of the principal dynamics of the network. We notice, though, that no classical centralities seem particularly capable to capture their behavior.

At this point, having described the general picture via MDS projections, we can now resort to a quantitative analysis of correlation data.

\begin{table}[htbp]
\centering
\caption{Maximum and minimum value of $\tau$ statistic for the different cases reported in the figures, $z$ values for the correlation test, pair of variables that achieve the extremal values.}\label{tab-cor}
\begin{tabular}{lcccccc}
\toprule
\textbf{network - case}  & $\tau_{M}$  & $z$ &  \textbf{pair} & $\tau_{m}$ & $z$  & \textbf{pair} \\
\midrule
A Fig. 8   & 0.89 & 56.4  & $W$,$K$ & 0.74 & 47.1 &  $W$,$D$ \\
B Fig. 9   & 0.86 & 49.0  & $B$,$K'$  & 0.34 & 20.3 &  $W$,$D$  \\
B Fig. 10  & 0.91 & 34.6  & $W$,$K$   & 0.33 & 13.1 &  $K$,$E$  \\
A Fig. 11 L  & 0.97 & 65.0  & $G$,$T$  & 0.41 & 27.7 &  $S$,$O$    \\
A Fig. 11 R  & 0.95 & 63.6  & $G'$,$T'$     & 0.58 & 38.9  & $S$,$O$ \\
B Fig. 13 L  & 0.98 & 29.2  & $G$,$T$     & 0.73 & 28.9  & $S$,$O$   \\
B Fig. 13 R  & 0.99 & 39.5  & $G'$,$T'$     & 0.24 & 9.37   & $T$,$O$   \\
A Fig. 16 L  & 0.84 & 56.0  & $H$,$D$ &  0.43 & 27.1  & $O$,$W$  \\
A Fig. 16 R & 0.83 & 55.4  & $T'$,$D$ & 0.60 & 39.5  & $S$,$B$  \\
B Fig. 18 L  & 0.83 & 55.7  & $G'$,$K$   & 0.31 & 19.9 &  $T'$,$D$  \\
B Fig. 18 L; $E_i > 0$ & 0.88 & 34.8 & $G'$,$K$  & 0.31 & 12.5  & $O$,$E$ \\
B Fig. 18 R  & 0.80 & 5.36   & $H'$,$K$ & 0.08 & 5.3   & $T$,$D$  \\
B Fig. 18 R; $E_i > 0$  & 0.84 & 32.1  & $G'$,$W$ & 0.12 & 5.1   & $T$,$E$   \\
\bottomrule
\end{tabular}
\end{table}

\section{Predicting the effective dynamical importance}
\label{sec-pred}
Centrality measures were introduced to provide an indication of the importance of nodes, predating or at least independently of the study of dynamical processes on networks.
In a preceding inspiring work \cite{iye13}, a structural indicator was studied, based upon the reduction in the size of the largest connected component of an undirected network, when nodes are removed in decreasing order with respect to either order, betweenness, eigenvector, or closeness centrality. In the analysis of scale free and exponential networks, the authors of \cite{iye13} observed that effectiveness of classical centralities to predict the effect of node removal follows the order $W > B > \mbox{ closeness } > E$, in almost all cases examined. They suggested that this could be the general situation in the absence of structured configuration of a network.
Yet, when dynamics is introduced on top of a static network, the different situations described in this paper---below and above criticality, Network A or Network B---suggest that the identification of the most relevant nodes in a dynamical process not only depends on the structure of the network, but also on the kind of dynamics that is evolving in the system, and most importantly on the goals that are driving this search.

We can envision various scenarios. For instance, when in the subcritical regime, one might want to control the maximum number of systems in the anomalous region at a certain time (think {\em e.g.} of a collection of machines to be serviced by a limited number of maintainers) in which case the target measure should be $H$; or, when each service has a cost, one needs to minimize the total number of affected systems after a single failure---$S$ being now the quantity to be studied. In the super-critical regime one might want to reduce the probability that an initial excitation leads to an infinite cascade, so that $O$ is the relevant dynamical indicator.

In these instances, to have a beforehand estimate of the most relevant nodes in the process (that is, {\em before} dynamics takes place and therefore when dynamical indicators are not available) one has still to rely only on {the static} centrality measures derived from the adjacency metric. It is therefore important to find the centrality measure with the highest correlation with the dynamical indicator under consideration, $H$ in the first example above, $S$ in the second, and $O$ in the third. When a perturbation happens, one should then act on the nodes in the anomalous situation orderly, according to the value of such centrality---or protect them in advance, when possible.

From an opposite viewpoint, what we have termed the anomalous state can actually be physically desirable: think for instance of a message being transmitted among nodes of a network only when these nodes are in the anomalous  state (better termed {\em active} in this context). Here, one would like that the message (the cascade carrying the message) reaches most nodes. The dynamical indicator to optimize would then be either $S$ or $S'$, the latter being the probability that the message reaches at least $\theta_S$ nodes, or $T$, $T'$ and $O$, describing the time-span of the cascade, if one aims at a durable excitation.
Knowledge of the centrality measure with the highest correlation to the appropriate dynamical indicator can then be used to single out nodes with the largest value of such centrality as those most important in such transmission.
The regime of the critical motion is particularly relevant in this context which is strictly related to neural activity \cite{beg07,arc06,arc10,fri12,ber17,cab20,kan19,lar12,lev07,lu16b,mag09,she13} and other interesting situations \cite{bot17,lar11,she09}.

\begin{figure*}
  \begin{center}
    \begin{tabular}{cc}
 \resizebox{60mm}{!}{\includegraphics[height=80mm, angle=270]{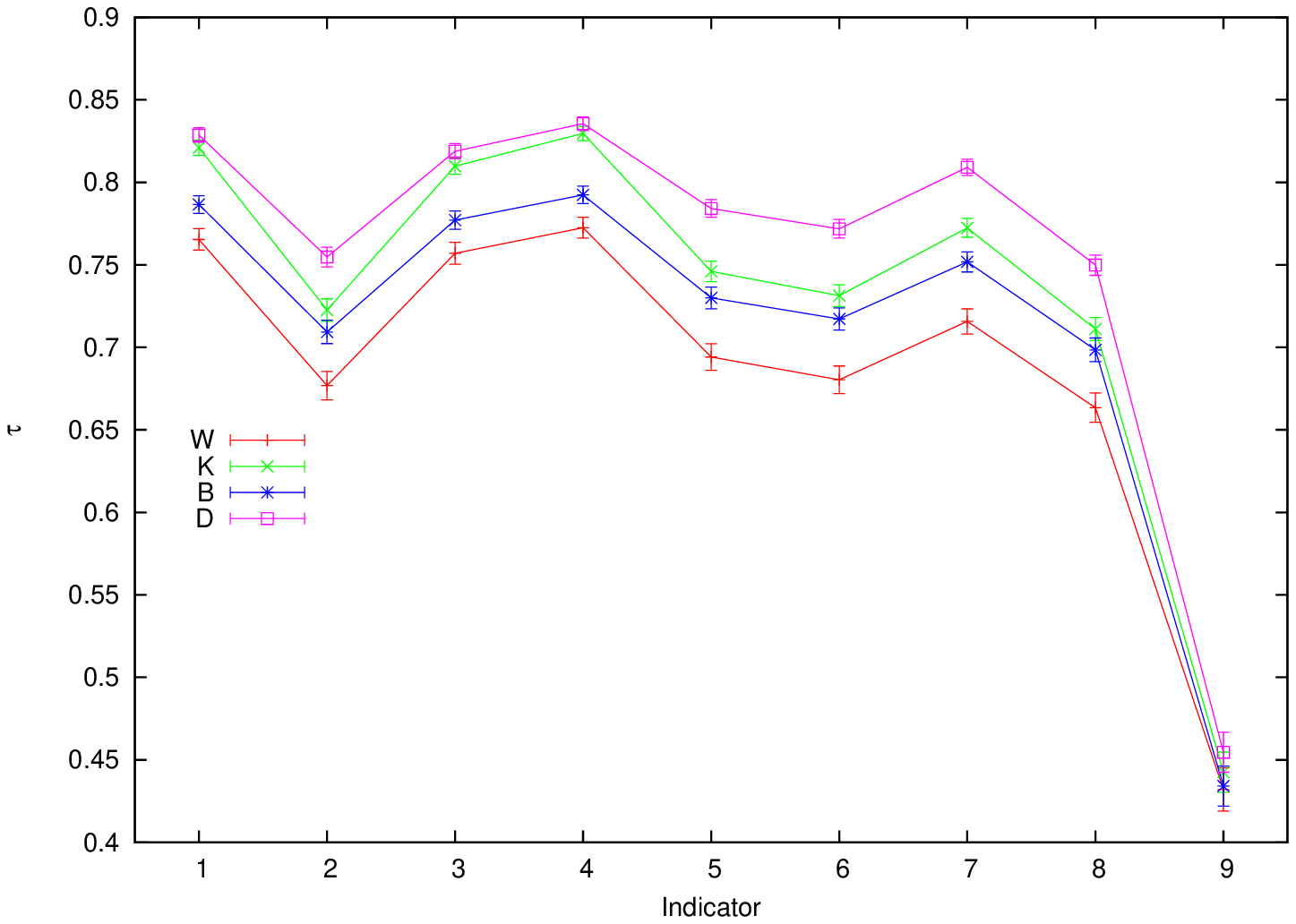}}   &
 \resizebox{60mm}{!}{\includegraphics[height=80mm, angle=270]{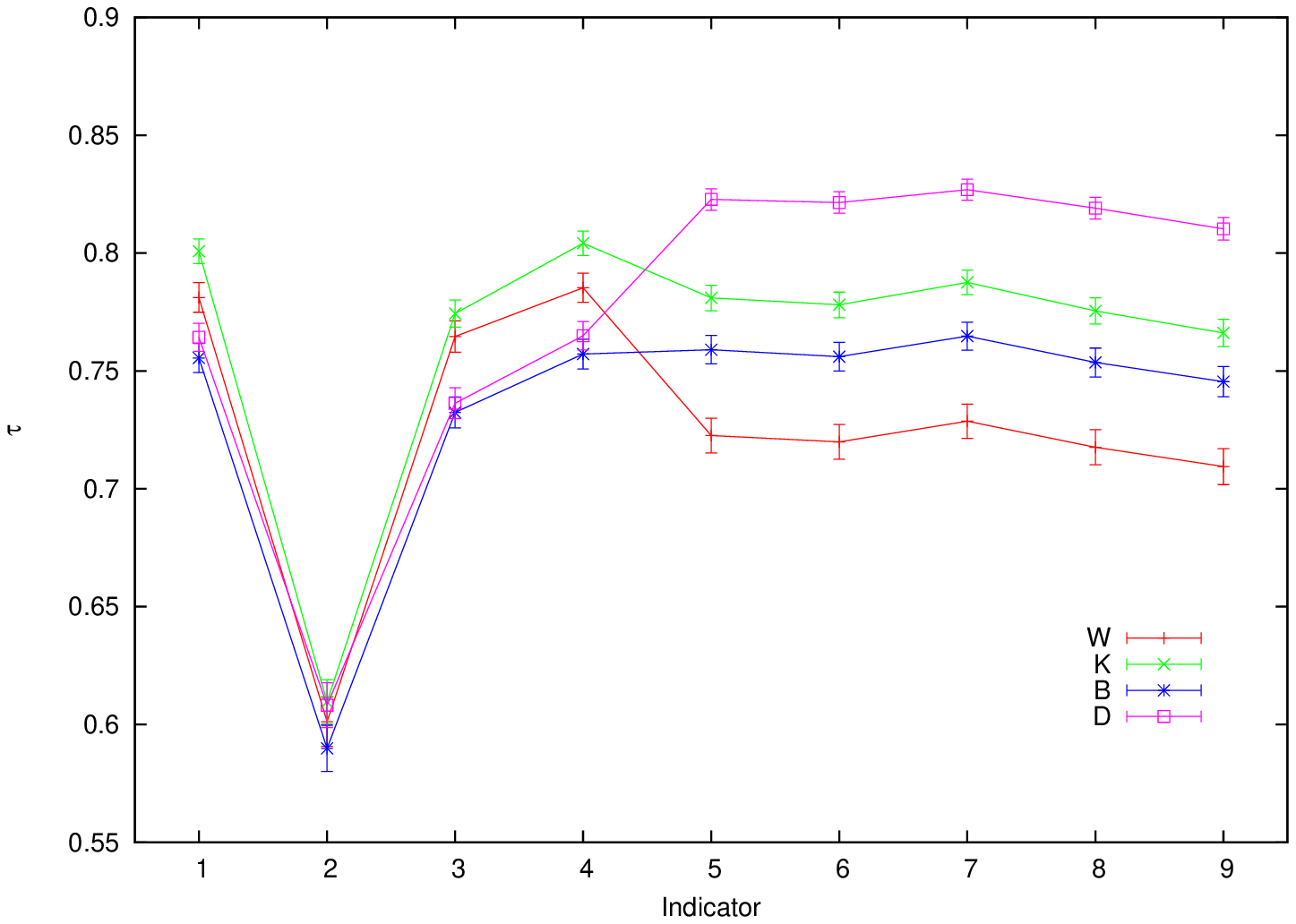}}  \\
    \end{tabular}
    \caption{Correlation functions of the centrality measures with the dynamical indicators.
    The left panel refers to Network A with $\kappa = 4.5 \; 10^{-3}$, the right panel to $\kappa = 5 \; 10^{-3}$. Error bars are $\pm 1$ standard deviation in the $\tau$ statistic obtained via the jackknifing estimate. See also table II and discussion in the text.  }
    \label{fig-neta-ling}
  \end{center}
\end{figure*}

These considerations motivate the principal question behind the investigation presented in this paper: which static centrality is best suited to forecast a given dynamical indicator. We start from Network A:
Figure \ref{fig-neta-ling} displays the $\tau$ correlations of the centrality measures $W,K,B,D$ (in ordinate) versus the dynamical indicators $G,S,T,H,G',S',T',H'$ and $O$, ordered as usual from one to nine, in abscissa. The left panel shows the critical case: correlations of the static centralities with the average and the tail indicators (from one to eight) are all above $\tau = .65$, a rather high value. They sharply drop to about $\tau=.45$ for $O$. This confirms what observed in the MDS projection, but Figure \ref{fig-neta-ling} adds more detail: precisely, it is observed that $D$ has the largest correlations with all dynamical indicators, followed by $K$, $B$ and $W$ in consistent order. We use the notation $D>K>B>W$ to indicate this fact: see table II.

In the supercritical regime, right panel of Figure \ref{fig-neta-ling}, we observe two regions: that of average indicators $\cal A$ (abscissae 1 to 4), and that of tail indicators $\cal T$ and $O$ (abscissae 5 to 9). In the first region no centrality appear to be preferable, being all statistics within error margin (since the values of $\tau$ are far from zero, we employ here the jackknifing estimate of the standard deviation \cite{arv69}. Notice the different scale with respect to the left panel:  correlation with indicator 2, that is $S$, is only seemingly exceptionally low, being $\tau \simeq .6$, while other data are above $\tau = .75$. When considering tail indicators $\cal T$ and $O$, the same order of the critical case clearly emerges, $D>K>B>W$. In particular, $O$ is well predicted by $D$, with $\tau > .8$. In summary, it appears that classical centralities well correlate with dynamical indicators for this type of network.

\begin{figure*}
  \begin{center}
    \begin{tabular}{cc}
      \resizebox{60mm}{!}{\includegraphics[height=80mm, angle=270]{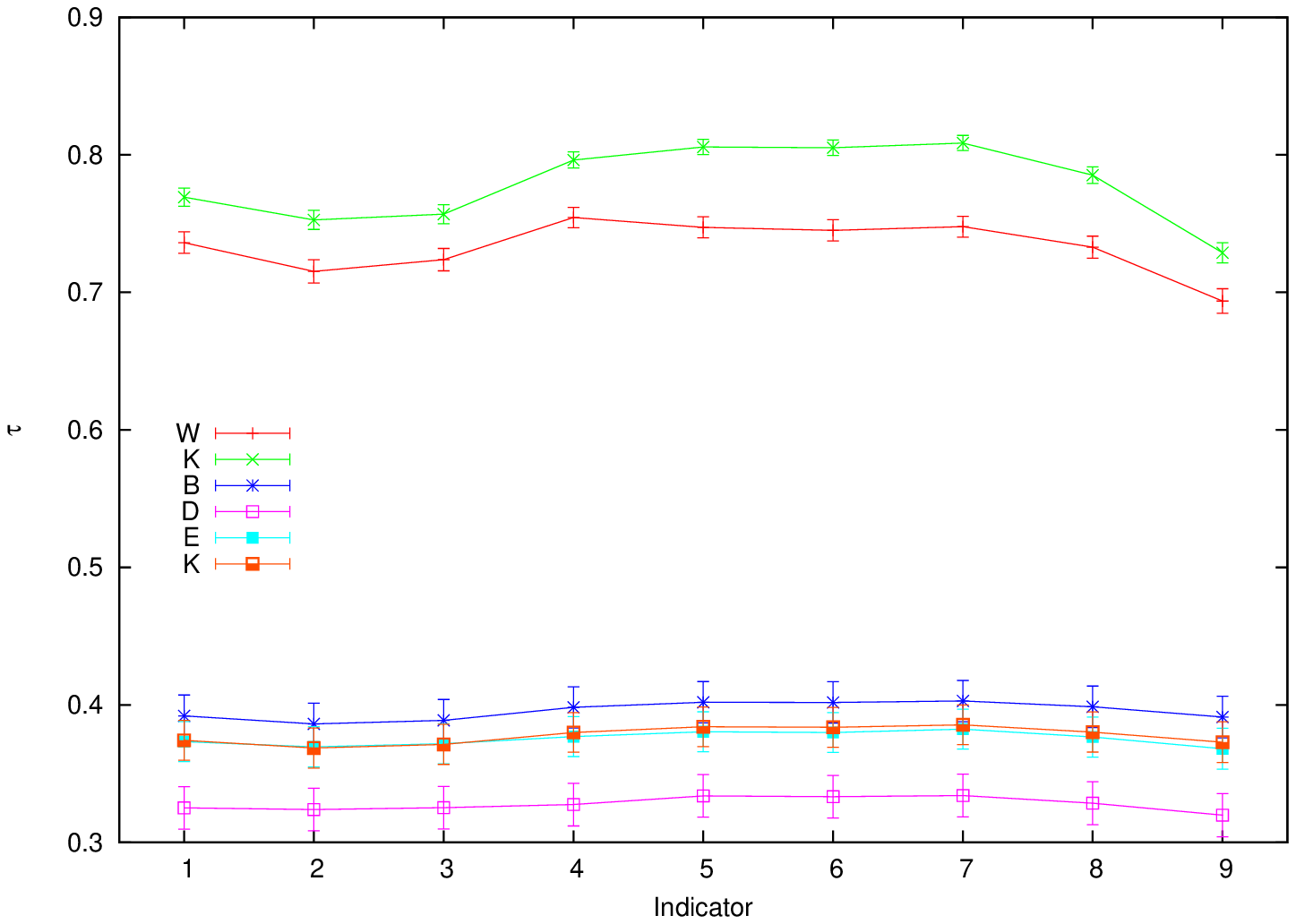}}   &
 \resizebox{60mm}{!}{\includegraphics[height=80mm, angle=270]{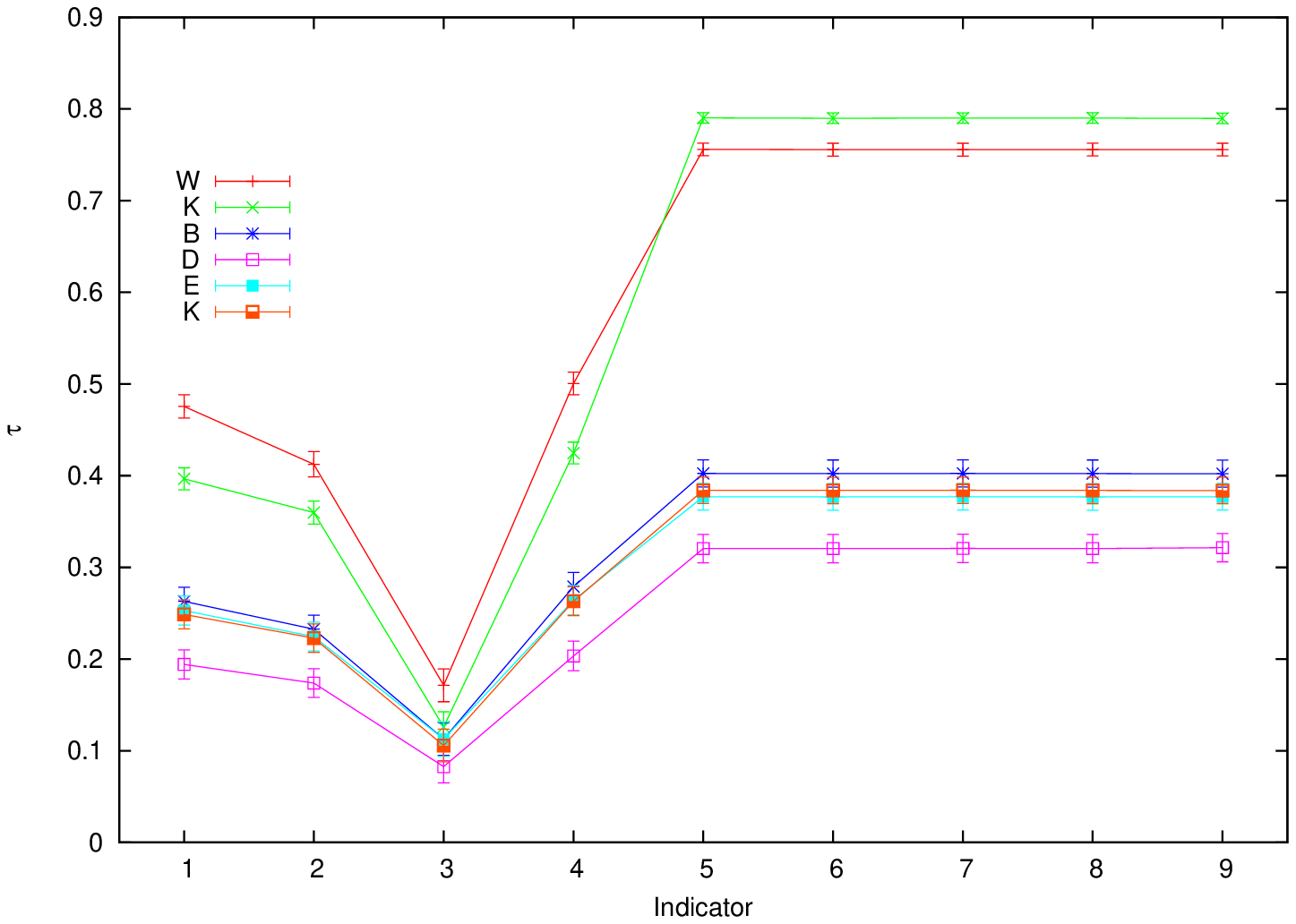}}  \\
    \end{tabular}
    \caption{Correlation functions of the centrality measures with the dynamical indicators.
    The left panel refers to Network B with $\kappa = 2.25 \; 10^{-3}$, the right panel to $\kappa = 3 \; 10^{-3}$. Error bars are $\pm 1$ standard deviation in the $\tau$ statistic obtained via the jackknifing estimate. See also table II and discussion in the text. }
    \label{fig-netb-ling}
  \end{center}
\end{figure*}

A largely different situation holds for Network B: Figure \ref{fig-netb-ling}. For small coupling the best centralities with respect to all dynamical indicators are $K$ and $W$, in that order, yielding a correlation value larger that $\tau=.7$, followed after a large gap by $B$ ($\tau < .4$), then by $E$ and $K'$ at almost coincident values of $\tau$, and finally by $D$, with a correlation barely above $\tau = .3$. Schematically, the order is $K > W \gg B > K' \simeq E > D$. It therefore seems that only $K$ and $W$ can be reliably trusted to predict dynamical behavior.

If we now turn to the right panel of the figure, for large coupling, we observe that static centralities correlate poorly with average indicators $\cal A$. The order in this case is
$W > K \gg B \geq K' \simeq E > D$, with all correlation values smaller than $\tau=.5$. To the contrary, centralities $K$ and $W$ achieve a high correlation with tail indicators $\cal T$ and $O$, of about $\tau=.8$, the former being the absolute best, while the other static centralities' performance is much worse, in the range of $.3 < \tau < .4$. The order is here $K > W \gg B > K' \simeq E > D$.

\begin{figure*}
  \begin{center}
    \begin{tabular}{cc}
      \resizebox{60mm}{!}{\includegraphics[height=80mm, angle=270]{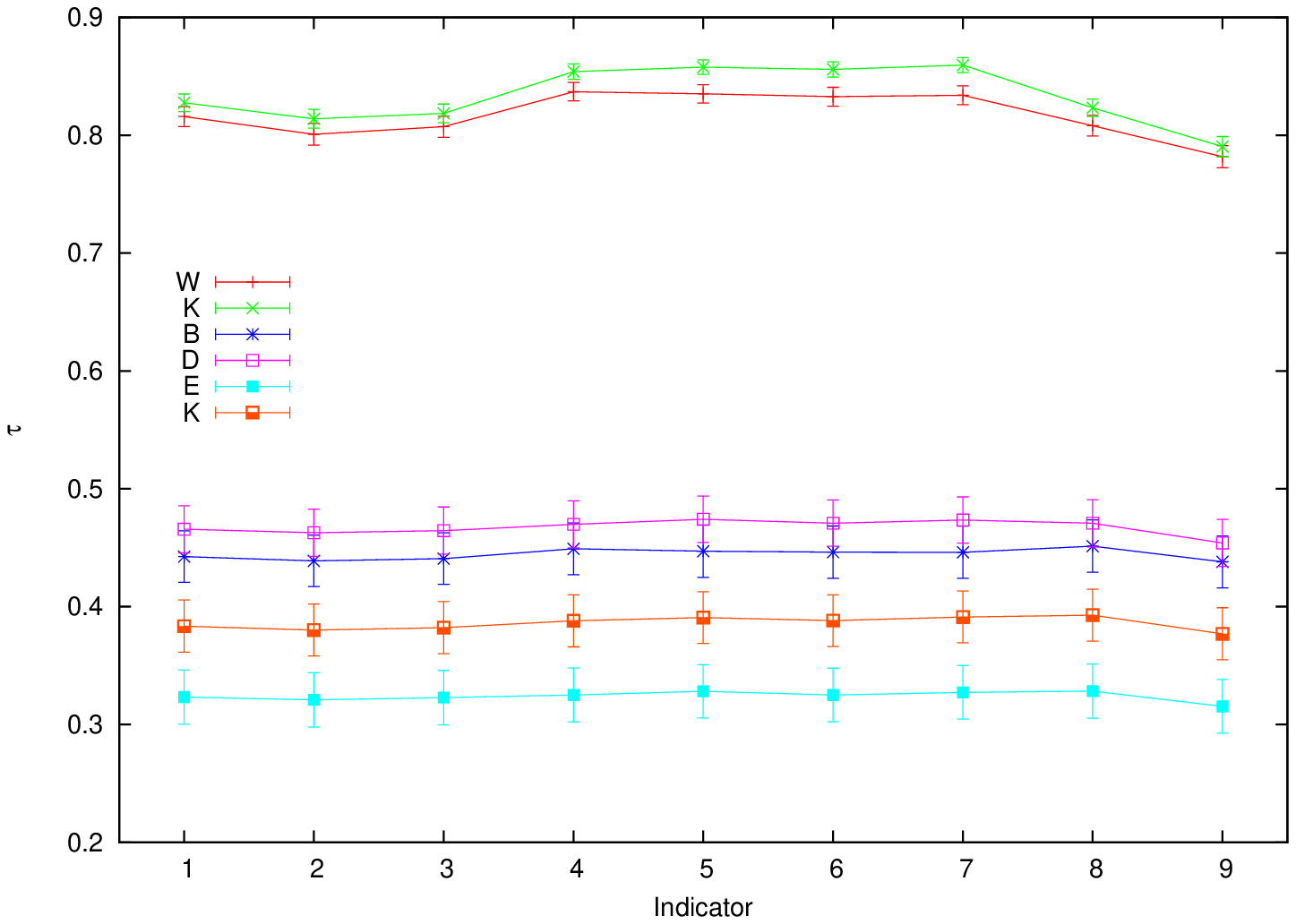}}   &
 \resizebox{60mm}{!}{\includegraphics[height=80mm, angle=270]{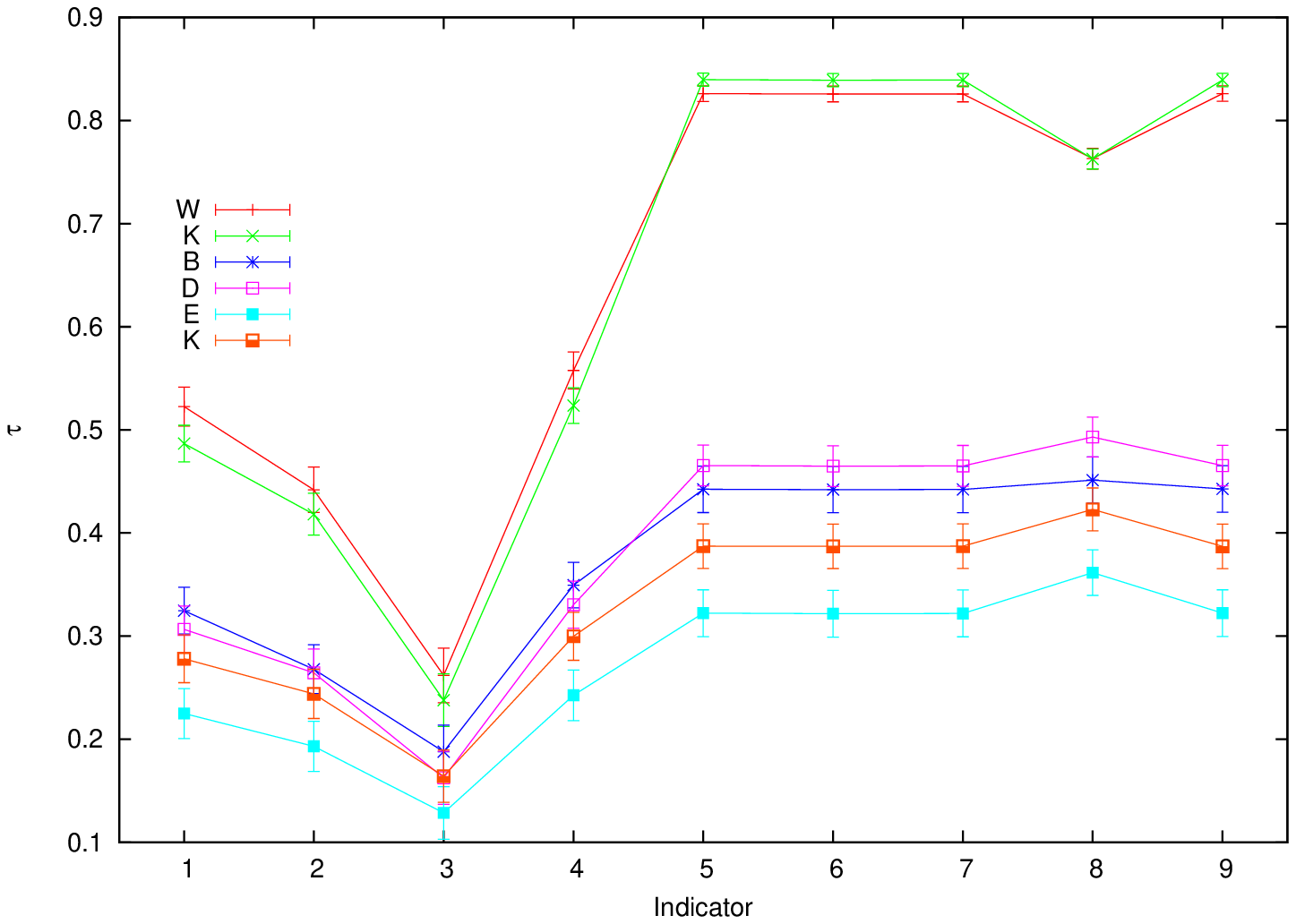}}  \\
    \end{tabular}
    \caption{Correlation functions of the centrality measures with the dynamical indicators.
    The left panel refers to Network B with $\kappa = 2.25 \; 10^{-3}$, the right panel to $\kappa = 3 \; 10^{-3}$. Only nodes with positive eigenvalue components have been considered. Error bars are $\pm 1$ standard deviation in the $\tau$ statistic obtained via the jackknifing estimate. See also table II and discussion in the text.}
    \label{fig-netb-lingpos}
  \end{center}
\end{figure*}

The analysis presented in Figure \ref{fig-netb-ling} has been performed including all nodes in Network B. As done previously, we can restrict consideration to nodes with positive eigenvalue component $E_i$. Results in this case are presented in Figure \ref{fig-netb-lingpos}, following the same scheme previously employed. For the lower value of $\kappa$ the ``best'' centralities are still $K$ and $W$, with increased correlations than in the previous case. There is still a large gap with the other centralities that also perform better than without selection of nodes, but still do not exceed the value $\tau=.5$. The order is now $K > W \gg D > B > K' > E$, where we notice that by effect of the selection of nodes $D$ goes from being the worst to the third best centrality (from $\tau \simeq .35$ to $\tau \simeq .47$) and $E$ is now---somehow surprisingly---the worst centrality.
The right panel of Figure \ref{fig-netb-lingpos}, for larger $\kappa$, is mostly analogous with that in Figure \ref{fig-netb-ling}, differences with the latter being the same as noticed for smaller $\kappa$. For average indicators $\cal A$ one can safely distinguish only the $W,K$ group from $B,D,K',E$, while for $\cal T$ and $O$ centralities $D$ and $B$ have larger correlations than $K'$ and $E$.

Table II collect these findings: it is therefore apparent that static centrality measures can be used to predict dynamical behaviors, but the choice of which specific centrality to employ strongly depends on network and dynamical regime.

\begin{table}[htbp]
\centering
\caption{Ordering of centrality measures according to their efficiency to correlate with dynamical indicators, for the two dynamical networks considered, in
different dynamical situations. The symbol $\geq$ indicates an order with weak statistical evidence, while in the case of $\simeq$ no ordering can be established. To the contrary, $>$ and $\gg$ indicate a clear and an overwhelming superiority between centralities, respectively. In the last three lines of the table, only nodes with positive eigenvalue centrality have been considered. See text for further discussion.}\label{tab-order}
\begin{tabular}{llcl}
\toprule
\textbf{Network} & $\kappa$  & \textbf{Indicators} & \textbf{Centralities} \\
\midrule
A & $4.5 \; 10^{-3}$ & ${\cal A, T}, O$ & $D>K>B>W$ \\
A & $5   \; 10^{-3}$ & ${\cal A}$       & $K \geq W \geq D \geq B$ \\
A & $5   \; 10^{-3}$ & ${\cal T}, O$    & $D > K > B > W $ \\
B & $2.25\; 10^{-3}$ & ${\cal A, T}, O$ & $K > W \gg B > K' \simeq E > D$ \\
B & $3 \; 10^{-3}$ & ${\cal A}$ &  $W > K > B \simeq E \simeq K' > D$ \\
B & $3 \; 10^{-3}$ & ${\cal T}, O $ & $K > W \gg B \geq K' \simeq E > D$  \\
B; $E_i > 0$ & $2.25\; 10^{-3}$ & ${\cal A, T}, O$ & $K \geq W \gg D \geq B > K' > E$ \\
B; $E_i > 0$ & $3 \; 10^{-3}$ & ${\cal A}$ &    $W \geq K  \gg B \geq D \geq K' > E$   \\
B; $E_i > 0$ & $3 \; 10^{-3}$ & ${\cal T}, O$ & $K \geq W \gg D \geq B \geq K' > E$ \\
\bottomrule
\end{tabular}
\end{table}

\section{Conclusions}
\label{sec-conc}

Centrality measures has been widely employed to interpret and predict the role of different nodes in dynamical processes on networks. These measures are based on the adjacency matrix of a network, often in a probabilistic setting, in which this matrix is replaced by a transition matrix that measures the intensity of different links between nodes. In this paper we have adopted a dynamical approach, by focusing on the phenomenon of excitation cascades that enabled us to define dynamical indicators of the importance of different nodes in initiating and propagating this process. We have studied these quantities in a model dynamical system mated with two prototypical networks and compared their classification of nodes with those obtained by standard centrality measures, obtaining a classification of their relations. Our results have revealed a rich variety of behaviors, so that the choice of a centrality measure as proxy of a dynamical indicator that is of relevance for a theoretical or practical purpose must be carefully pondered.

\section*{Data Availability Statement}

Fortran codes employed in this research are available on request from the leading author.

\section*{Acknowledgements}
This research was partially supported by INFN, project Mathdynsys.

\section*{Declaration of generative AI and AI-assisted technologies in the manuscript preparation process}
During the preparation of this work the authors used Claude (Claude Sonnet 5.5, Anthropic) in order to convert the \LaTeX\ manuscript to the Arxiv format and to prepare the Bib\TeX\ bibliography file. After using this tool, the authors reviewed and edited the content as needed and take full responsibility for the content of the published article.

\nocite{afr07,alb04,alb02,alb00,all09,and12,arv69,bar99,bea65,beg07,beg03,ben13,be15,ber17,bla06,boc06,bon72,bon87,bot17,bra01,cab20,cal00,ca22,cir25,coh00,coh10,coh03,cru03,cru04,arc10,arc06,erd59,eur02,fre77,fre79,fri12,ham14,har89,hol02,iye13,jeo01,ka17,kan19,kar14,kat53,ken38,kin05,klem12,koi10,lar12,lar11,lev07,li12,lu16,lu16b,mag09,manxx,mar01,mea92,mon06,new03,new08,new10,ne01,nos22,old19,pik02,pol93,res06,rul02,sch11,sha15,she13,she09,sta94,wat98}
\bibliographystyle{unsrtnat}
\bibliography{epi-refs}

\end{document}